\RequirePackage{fix-cm}
\documentclass[pdflatex,sn-mathphys,Numbered]{sn-jnl}%

\usepackage{graphicx}%
\usepackage{multirow}%
\usepackage{amsmath,amssymb,amsfonts}%

\usepackage[title]{appendix}%
\usepackage{xcolor}%
\usepackage{textcomp}%
\usepackage{manyfoot}%
\usepackage{booktabs}%
\usepackage{algorithm}%
\usepackage{algorithmicx}%
\usepackage{algpseudocode}%
\usepackage{listings}%
\usepackage{lineno}
\usepackage{bm}
\usepackage{braket}

\begin{document}


\title{Altermagnetic control of singlet–triplet pairing competition under nonlocal attraction}

\author*[1]{\fnm{Shuning} \sur{Tan}\email{sntan@ysu.edu.cn}}
\author[1]{\fnm{Jiayi} \sur{Shi}}
\author[1]{\fnm{Zhe} \sur{Li}}
\author[2]{\fnm{Minghuan} \sur{Zeng}}
\author[3]{\fnm{Huaiming} \sur{Guo}}
\author[4]{\fnm{Tao} \sur{Ying}}
\author*[5,6]{\fnm{Ho-Kin} \sur{Tang}\email{denghaojian@hit.edu.cn}}
\author*[7,8]{\fnm{Zhangkai} \sur{Cao}\email{caozhangkai@mail.bnu.edu.cn}}
\author[7]{\fnm{Su-Huai} \sur{Wei}}

 \affil[1]{\orgdiv{Key Laboratory for Microstructural Material Physics of Hebei Province, School of Science},
 \orgname{Yanshan University},
 \city{Qinhuangdao} \postcode{066004},
 \country{China}}

 \affil[2]{\orgdiv{School of Physical Science and Engineering},
 \orgname{Beijing Jiaotong University},
 \city{Beijing} \postcode{100044},
 \country{China}}

\affil[3]{\orgdiv{School of Physics},
\orgname{Beihang University},
\city{Beijing} \postcode{100191},
\country{China}}

 \affil[4]{\orgdiv{School of Physics},
 \orgname{Harbin Institute of Technology},
 \city{Harbin} \postcode{150001},
 \country{China}}

 \affil[5]{\orgdiv{School of Science},
 \orgname{Harbin Institute of Technology},
 \city{Shenzhen} \postcode{518055},
 \country{China}}

 \affil[6]{\orgdiv{Shenzhen Key Laboratory of Advanced Functional Carbon Materials Research and Comprehensive Application},
 \city{Shenzhen} \postcode{518055},
 \country{China}}

 \affil[7]{\orgdiv{Eastern Institute for Advanced Study},
 \orgname{Eastern Institute of Technology},
 \city{Ningbo} \state{Zhejiang} \postcode{315200},
 \country{China}}

\affil[8]{\orgdiv{School of Physical Sciences},
\orgname{University of Science and Technology of China},
\city{Hefei} \postcode{230026},
\country{China}}

\abstract{Altermagnets can exhibit momentum-dependent spin splitting at zero
net magnetization. How does this splitting change the balance between singlet
and triplet pairing when both are favoured by the same nearest-neighbour
attraction? Using constrained-path quantum Monte Carlo for an extended Hubbard
model with onsite repulsion, we find that, in the spin-isotropic
limit, increasing the nearest-neighbour attraction shifts the peak
of the connected singlet $d$-wave response from the finite
centre-of-mass momenta $(\pi,0)$ and $(0,\pi)$ to zero momentum.
For strongly anisotropic spin-dependent hopping, the symmetry-related
equal-spin $p_x^{\uparrow\uparrow}$ and $p_y^{\downarrow\downarrow}$
peaks overtake the largest connected $d$-wave peak as the
attraction increases.
The orthogonal distortions of the two spin-resolved Fermi surfaces reduce
the phase space for uniform opposite-spin pairing, while states at opposite
momenta remain degenerate within each spin band. Real-space correlations
and finite-size trends further indicate that the equal-spin
$p_x^{\uparrow\uparrow}$ response is more spatially persistent than the
symmetric opposite-spin triplet $p_x^{\uparrow\downarrow}$ response.
The altermagnetic band geometry thus selects the internal bond
orientation of the leading triplet pairs more sharply than their
centre-of-mass momentum. Our findings suggest a possible route
to realizing equal-spin $p$-wave pairing in cuprate
superconductors through proximity to a $d$-wave altermagnet.}


\keywords{Altermagnetism, extended Hubbard model, finite-momentum $d$-wave pairing, $p$-wave triplet pairing, quantum Monte Carlo}



\maketitle
\section*{Introduction}

The spin, spatial structure, and centre-of-mass momentum of
Cooper pairs emerge from the interplay between electronic
interactions and the states available for pairing.
Antiferromagnetic fluctuations can favour sign-changing singlet pairing, while
ferromagnetic fluctuations can favour triplet pairing~\cite{Monthoux2007Superconductivity}.
In collinear altermagnets, spin-group symmetries allow momentum-dependent spin
splitting at zero net magnetization~\cite{Smejkal2022Emerging,Smejkal2022Beyond,Bai2024Altermagnetism,Jungwirth2025Altermagnetism,Roig2024Minimal,McClarty2024Landau}.
How does this spin splitting reshape singlet--triplet competition and
redistribute pairing correlations among spin components and bond
orientations in the presence of a nonlocal attraction?

In metallic altermagnets, opposite-spin electronic states are related
by combined spin and crystal rotations in the nonrelativistic limit.
Their spin-resolved Fermi surfaces can therefore exhibit
symmetry-related anisotropies, with a spin splitting that changes sign
across momentum space~\cite{Smejkal2022Beyond,Smejkal2022Emerging,
Hayami2019Momentum}.
Such momentum-dependent spin splitting has been observed by
photoemission spectroscopy in MnTe~\cite{krempasky2024kramers}
and CrSb~\cite{reimers2024crsb_natcomm}.
These anisotropies reshape the momentum matching of opposite-spin
electrons, making the pairing tendencies sensitive to both the internal
orbital symmetry and the centre-of-mass momentum of the pairs.
Theoretical studies have predicted zero-field finite-momentum Cooper
pairing~\cite{Zhang2024FiniteMomentum,Chakraborty2024}
and changes between singlet and triplet states as the altermagnetic
splitting is varied~\cite{Hong2025AltermagneticPwave}.
The consequences extend to correlated systems, where studies have
found stripe-associated pair-density-wave (PDW) correlations in a doped
altermagnetic Mott
insulator~\cite{Chen2026AltermagneticMottPDW}
and enhanced $d$-wave correlations accompanied by a triplet $p$-wave
component in a repulsive spin-anisotropic Hubbard model without explicit
nonlocal attraction~\cite{Liu2026AltermagneticDoping}.
Together, these findings show that altermagnetism can reorganize both
the spin and momentum structure of pairing, with the outcome depending
on the interaction setting.
They motivate examining how an additional nonlocal attraction changes
the balance between competing singlet and triplet correlations in the
presence of local repulsion.

The extended Hubbard model provides a natural framework for this
problem. In the doped repulsive Hubbard model, the tendency towards
spin-singlet $d_{x^2-y^2}$-wave (hereafter $d$-wave) pairing associated
with antiferromagnetic correlations is well
established~\cite{Lee2006Doping,Scalapino1995Case,Moriya2003Spin,
Maier2005Systematic}. The long-distance behaviour of these correlations is sensitive
to the underlying band structure and competing stripe
correlations~\cite{Zheng2017Stripe,Jiang2019Superconductivity,
Qin2020Absence,Xu2024Coexistence}.
An additional effective nearest-neighbour attraction, $V<0$, is
motivated by angle-resolved photoemission measurements on doped
cuprate chains~\cite{Chen2021NearNeighborAttraction}.
Variational non-Gaussian exact-diagonalization calculations show
that nonlocal electron--phonon coupling can generate such an
attraction~\cite{Wang2021PhononNN}.
This attraction supplies attractive components to the even-parity
extended-$s$ and $d$-wave channels and the odd-parity $p$-wave
pairing channels~\cite{Hu2026PairingInstability}.
Quantum Monte Carlo (QMC) calculations within the dynamical cluster
approximation find enhanced $d$-wave pairing
tendencies~\cite{Jiang2022Enhancing}, while density-matrix
renormalization group (DMRG) calculations on cylinders find
strengthened singlet pairing
correlations~\cite{Peng2023Enhanced}.
DMRG on chains and constrained-path QMC (CPQMC) on the square
lattice also find dominant triplet $p$-wave correlations at
selected fillings and interaction
strengths~\cite{Qu2022TripletNN,Cao2025DominantP}.
These results show that nearest-neighbour attraction can reinforce
the singlet competitor as well as promote triplet pairing.
Our previous attractive-$U$ CPQMC study examined directional
equal-spin pairing against an onsite $s$-wave
background~\cite{Tan2026OrientedTriplet}.
In the presence of onsite Coulomb repulsion, the nonlocal singlet
$d$-wave channel becomes a central competitor.
The question is therefore how the combined tuning of
nearest-neighbour attraction and altermagnetic spin splitting
changes the balance between $d$- and $p$-wave correlations,
and which bond orientation is favoured within each equal-spin sector.

Here we use constrained-path quantum Monte Carlo
(CPQMC)~\cite{Zhang1995ConstrainedPath,Zhang1997ConstrainedPath}
to resolve the competition between singlet $d$-wave pairing and
all six spin and orbital components of triplet $p$-wave pairing
in the repulsive extended Hubbard model.
We find that, in the connected (bubble-subtracted) pairing
correlations, nonlocal attraction and spin-dependent hopping
anisotropy jointly reshape the leading pairing channel and the
centre-of-mass momentum of singlet correlations.
Near the spin-isotropic limit, increasing attraction shifts the
$d$-wave response from a finite-momentum tendency towards
enhanced uniform correlations.
Strong spin-dependent hopping anisotropy suppresses uniform
opposite-spin pairing correlations, increasing the relative
prominence of finite-momentum $d$-wave correlations and,
together with sufficiently strong nearest-neighbour attraction,
favouring dominant equal-spin $p$-wave correlations.
The symmetry-related $p_x^{\uparrow\uparrow}$ and
$p_y^{\downarrow\downarrow}$ components overtake the $d$-wave
channel, while the other equal-spin components remain weaker,
revealing spin-resolved orbital selectivity.
The equal-spin $p_x^{\uparrow\uparrow}$ correlations are also
more persistent than those of the symmetric opposite-spin
component.
These results identify the combined tuning of nonlocal
attraction and spin-dependent band geometry as a route to
directional equal-spin pairing correlations in the presence
of onsite Coulomb repulsion.

\section*{Results}

\subsection*{Model and correlation diagnostics}
\label{sec:model}

To independently tune the nearest-neighbour attraction
and the spin-dependent hopping anisotropy, we consider
a spin-anisotropic extended Hubbard model on a two-dimensional square lattice,
\begin{equation}
\begin{aligned}
H ={}&
-\sum_{i,\sigma}\sum_{\ell=\hat{x},\hat{y}}
t_{\ell\sigma}
\left(c^{\dagger}_{i\sigma}c_{i+\ell,\sigma}+\mathrm{H.c.}\right)
+U\sum_i n_{i\uparrow}n_{i\downarrow}
\\
&+V\sum_i\sum_{\ell=\hat{x},\hat{y}}
\sum_{\sigma,\sigma'}n_{i\sigma}n_{i+\ell,\sigma'}.
\end{aligned}
\label{eq:model}
\end{equation}
Here \(c^{\dagger}_{i\sigma}\) creates a fermion with spin \(\sigma\) at site \(i\), and \(n_{i\sigma}=c^{\dagger}_{i\sigma}c_{i\sigma}\). We fix the onsite repulsion at $U/t=3$ and vary the nearest-neighbour (NN) interaction
$V\leq0$, including $V=0$ as a reference. The hopping amplitudes are
$t_{x\uparrow}=t_{y\downarrow}=t$ and $t_{y\uparrow}=t_{x\downarrow}=\alpha t$, with $t=1$
setting the energy scale. The two noninteracting spin bands coincide at \(\alpha=1\); decreasing \(\alpha\) deforms their Fermi surfaces along orthogonal directions. We work at filling $n=(N_\uparrow+N_\downarrow)/N\simeq0.85$ with balanced spin populations, $N_\uparrow=N_\downarrow$. The hopping pattern and representative Fermi surfaces are shown in Fig.~\ref{fig:phase}b, and the noninteracting spin-resolved band dispersions in Supplementary Fig.~\ref{fig:supp_band_dispersion}. At fixed \(t\), reducing \(\alpha\) narrows the bandwidth
\(W=4t(1+\alpha)\), changing the interaction-to-bandwidth ratios for finite interactions.
The hopping pattern imposes a momentum-dependent spin splitting
of \(d_{x^2-y^2}\) symmetry. Interfacial hybridization with a
\(d\)-wave altermagnet could provide a route to such a splitting
in an adjacent layer~\cite{Zhu2026AMProximity}.
An altermagnetic proximity effect has recently been demonstrated
in a Dirac-semimetal--altermagnet
heterostructure~\cite{Li2026AltermagneticProximity}.
Here we examine how this spin-dependent kinetic background
reshapes pairing correlations in the presence of onsite repulsion
and nearest-neighbour attraction.

Fig.~\ref{fig:phase}a summarizes the pairing channels. The singlet sector comprises the even-parity extended-$s$ ($s'$), $d_{x^2-y^2}$ ($d$), and
$d_{xy}$ channels. For each odd-parity bond orientation, $p_x$ or $p_y$, we resolve the
two equal-spin components and the symmetric opposite-spin component. We evaluate the momentum-resolved bubble-subtracted correlations
\begin{equation}
N^{\rm eff}_{\ell}(\bm Q)
=
\frac{1}{N}\sum_{i,j}
\mathrm e^{\mathrm i\bm Q\cdot(\bm r_i-\bm r_j)}
C^{\rm eff}_{\ell}(i,j),
\label{eq:pair_momentum}
\end{equation}
where \(N=L^2\) and \(C^{\rm eff}_{\ell}(i,j)\) is the connected
equal-time real-space pairing correlation between the locally
normalized pair operators anchored at sites \(i\) and \(j\),
as defined in Methods. We distinguish the pair
center-of-mass momentum \(\bm Q\) from single-particle momentum
\(\bm k\); uniform pairing corresponds to \(\bm Q=0\).
For comparisons with the unsubtracted data, we write
\(N^{\rm full}_{\ell}(\bm Q)
=N^{\rm bubble}_{\ell}(\bm Q)+N^{\rm eff}_{\ell}(\bm Q)\).
The full and bubble terms are Fourier transforms of the corresponding
real-space quantities with the same normalization. The bubble is
constructed from the one-body density matrices of the same interacting
calculation. A negative \(N_\ell^{\rm eff}(\bm Q)\) therefore means that the full
equal-time pair correlation at that momentum lies below the normal
Wick contribution for the same channel. Unless explicitly labelled as full, the pairing responses
discussed below are the connected equal-time structure
factors $N^{\mathrm{eff}}_{\ell}$.
The term pairing vertex refers to this bubble-subtracted
quantity, not to an irreducible pairing interaction.

\subsection*{Pairing-regime map}
\label{sec:pairing_map}

\begin{figure*}[t]
    \centering
    \includegraphics[width=\textwidth]{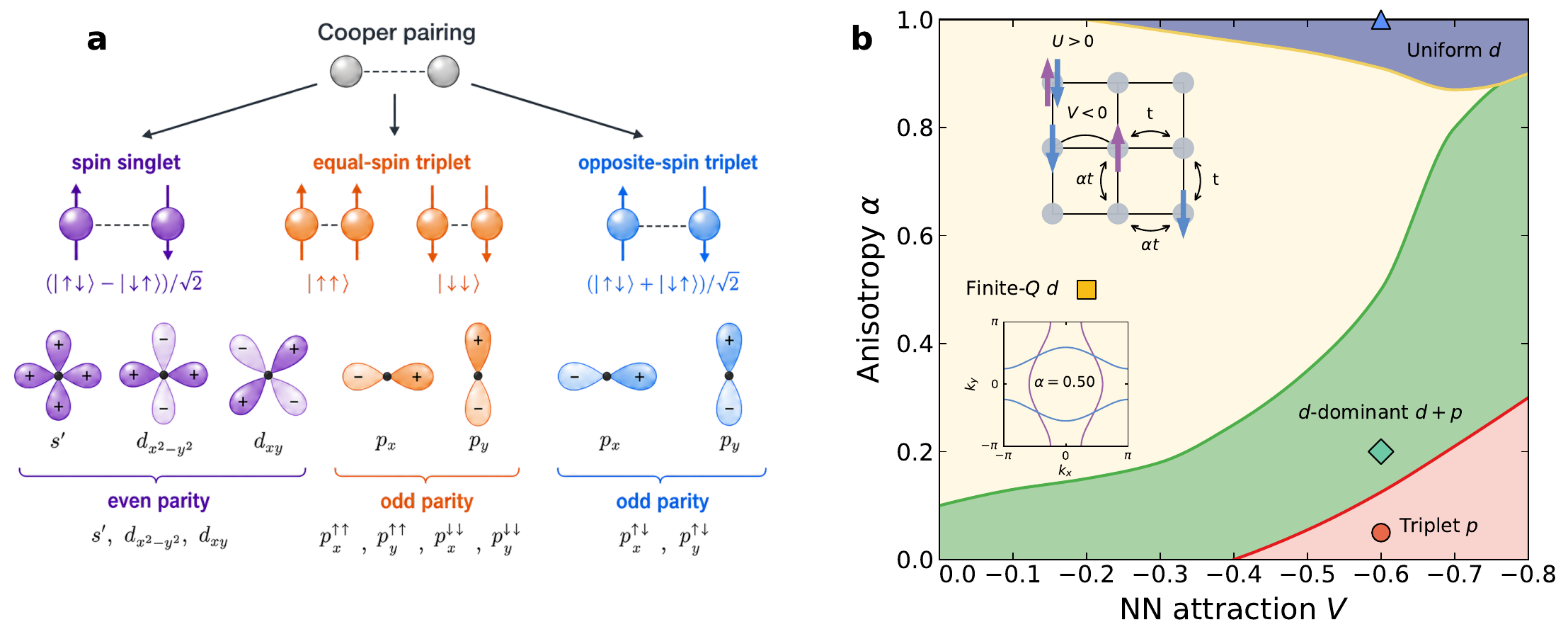}
    \caption{%
    \textbf{Pairing channels and dominant pairing-regime map.}
    \textbf{a}, Even-parity singlet and odd-parity triplet bond-pairing channels.
    \textbf{b}, CPQMC results on a \(16\times16\) lattice at
    \(U=3\), \(t=1\), and \(n\simeq0.85\).
    Relative peak weights and characteristic momenta of the
    normalized connected \(d\)- and \(p\)-wave responses define
    uniform-\(d\), finite-\(Q\) \(d\), intermediate \(d\)-dominant,
    and directional equal-spin-\(p\) correlation regimes.
    The intermediate region contains \(d\)-leading points with
    a competitive triplet response, defined by \(0.5<M_p/M_d<1\).
    For the triplet sector, the peak is selected from all six
    spin--orientation components. Colored markers identify the
    points analyzed in Fig.~\ref{fig:pairing_maps}.
    Insets show the hopping pattern and noninteracting
    spin-resolved Fermi surfaces at \(\alpha=0.5\).
    Boundaries are guides to the finite-size crossovers,
    not thermodynamic phase boundaries.
    }
    \label{fig:phase}
\end{figure*}

To establish how nearest-neighbour attraction and hopping
anisotropy redistribute the pairing correlations, we compare
the normalized connected responses in the singlet \(s'\),
\(d\), and \(d_{xy}\) channels and all six spin--orientation
components of triplet \(p\)-wave pairing
[Fig.~\ref{fig:phase}b].
For each channel \(\ell\), we define its peak weight and
characteristic momentum as
\begin{equation}
\begin{aligned}
M_\ell(V,\alpha)
&=\max_{\mathbf Q}N_\ell^{\mathrm{eff}}(\mathbf Q;V,\alpha),\\
N_\ell^{\mathrm{eff}}(\mathbf Q_\ell^\ast;V,\alpha)
&=M_\ell(V,\alpha).
\end{aligned}
\label{eq:vertex_maximum}
\end{equation}
Here \(\mathbf Q_\ell^\ast\) denotes any momentum on the finite
lattice at which the peak weight is attained. Symmetry-related
maxima are counted as equivalent. For the triplet sector,
\(M_p\) is the largest peak among all six spin--orientation
components. The ratio \(R_{p/d}=M_p/M_d\) compares peak
correlation weights within the normalization convention specified
in Methods. The map is based on \(L=16\) data and classifies
dominant correlations rather than established thermodynamic phases.

Figure~\ref{fig:phase}b distinguishes four correlation regimes.
For \(R_{p/d}\leq0.5\), the uniform-\(d\) and finite-\(\mathbf Q\)
\(d\) regimes are distinguished by whether the \(d\)-wave peak
occurs at zero or finite pair momentum, respectively.
Points with \(0.5<R_{p/d}<1\) are assigned to the intermediate
\(d\)-dominant regime, where the largest triplet peak exceeds
half the \(d\)-wave peak while the latter remains larger.
For \(R_{p/d}>1\), the largest triplet peak exceeds the
\(d\)-wave peak, defining the triplet-dominant regime.

Lowering the intermediate-regime cutoff from \(0.5\) to
\(0.4\) expands this regime into the finite-\(\mathbf Q\)
\(d\) region, whereas raising it to \(0.6\) narrows the regime.
In each case, the boundary with the triplet-dominant region
is set by \(R_{p/d}=1\)
[Supplementary Fig.~\ref{fig:supp_ratio_cutoff}].
The ratio characterizes relative peak magnitudes; it does not
by itself establish simultaneous enhancement relative to a
reference state or a mixed-parity condensate.
Because \(M_p\) is maximized over all six triplet components,
the ratio alone does not identify the spin and bond structure
of the leading triplet response. These component-resolved
structures are examined in the following subsection.

The assignment of pairing regimes takes into account the
spatial character of the correlations as well as their peak
weights. Although the \(s'\) channel exhibits a large response
when all pair separations are included, its weight is
predominantly concentrated at short distances and decreases
substantially when the shortest-distance contributions are
removed
[Supplementary Fig.~\ref{fig:supp_singlet_distance_filter}].
This short-range character is also consistent with its broad
momentum-space maximum
[Supplementary Fig.~\ref{fig:supp_extended_s_momentum}].
We therefore exclude the unfiltered \(s'\)-wave peak from
the peak-weight comparison used to assign the dominant
pairing regimes in Fig.~\ref{fig:phase}b.
The \(d_{xy}\) response remains weak throughout the parameter
range examined
[Supplementary Fig.~\ref{fig:supp_dxy_momentum}],
so it does not define a distinct dominant region.
Following this assessment of all calculated channels,
the regimes displayed in Fig.~\ref{fig:phase}b are classified
by the relative peak weights and characteristic momenta
of the \(d\)- and \(p\)-wave connected responses.

\subsection*{Momentum-space pairing structure}
\label{sec:momentum_fingerprints}

\begin{figure*}[t]
    \centering
    \includegraphics[width=\textwidth]{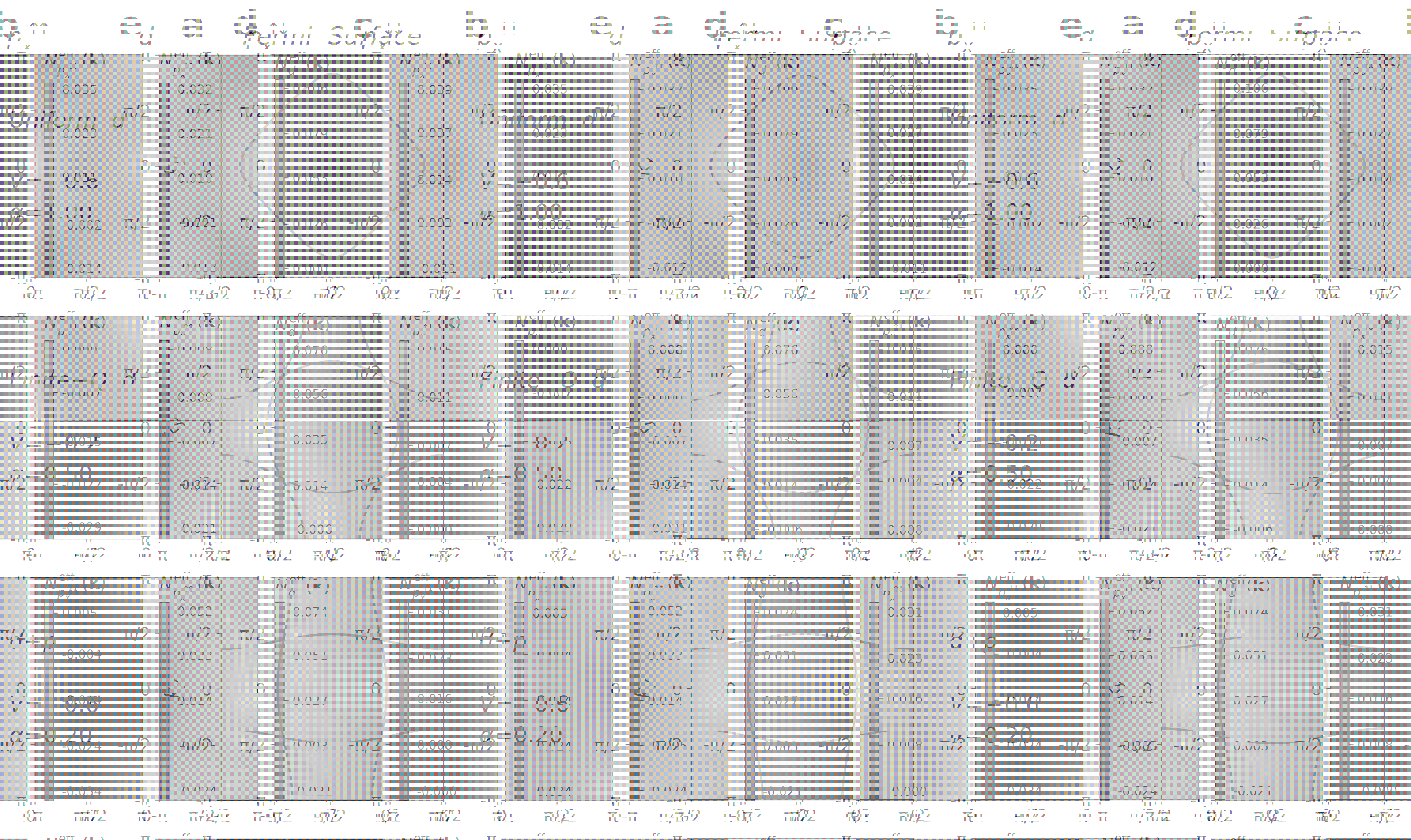}
    \caption{%
    \textbf{Noninteracting Fermi surfaces and momentum-resolved pairing correlations.}
    From top to bottom, rows show the uniform-\(d\) \((V=-0.6,\alpha=1.00)\), finite-\(\bm Q\) \(d\) \((V=-0.2,\alpha=0.50)\), \(d\)-dominant \(d+p\) \((V=-0.6,\alpha=0.20)\), and equal-spin \(p\)-dominated \((V=-0.6,\alpha=0.05)\) points selected in Fig.~\ref{fig:phase}b.
    \textbf{a}, Noninteracting spin-up (magenta) and spin-down (blue) Fermi surfaces, which coincide at \(\alpha=1\).
    \textbf{b--e}, Connected vertices in the \(d\), \(p_x^{\uparrow\uparrow}\), \(p_x^{\downarrow\downarrow}\), and symmetric opposite-spin \(p_x^{\uparrow\downarrow}\) channels, respectively, on a \(16\times16\) lattice. Panel~\textbf{a} uses the single-particle momentum \(\bm k\). In panels \textbf{b--e} the plotted
    coordinates denote the pair centre-of-mass momentum \(\bm Q\).
    Each map in \textbf{b--e} has its own color scale.
    }
    \label{fig:pairing_maps}
\end{figure*}

To identify the spin and bond structure of the leading
triplet correlations and their characteristic pair momenta,
we examine the momentum-resolved pairing responses at one
representative point from each of the four regimes in
Fig.~\ref{fig:phase}b [Fig.~\ref{fig:pairing_maps}]. The first, third
and fourth rows share the same attraction, \(V=-0.6\), allowing a
direct comparison across \(\alpha=1.00\), \(0.20\) and \(0.05\).
At \((V,\alpha)=(-0.6,1.00)\), the noninteracting spin-up and
spin-down Fermi surfaces coincide [Fig.~\ref{fig:pairing_maps}a],
and the connected \(d\)-wave response peaks at \(\Gamma=(0,0)\),
with secondary weight at \(X=(\pi,0)\) and \(Y=(0,\pi)\)
[Fig.~\ref{fig:pairing_maps}b].
The second row illustrates the finite-\(\bm Q\) \(d\)-wave regime
at \((V,\alpha)=(-0.2,0.50)\). At this point, the two Fermi
surfaces are elongated along orthogonal directions and the connected
\(d\)-wave response peaks at \(X\) and \(Y\)
[Fig.~\ref{fig:pairing_maps}a,b].

At \(V=-0.6\) and \(\alpha=0.20\), the connected \(d\)-wave
response peaks at finite momentum, and the equal-spin
\(p_x^{\uparrow\uparrow}\) response forms a pronounced ridge
along \(Q_y\). The \(p_x^{\uparrow\uparrow}\) peak lies below
the \(d\)-wave peak but above those of the \(p_x^{\downarrow\downarrow}\)
and symmetric opposite-spin \(p_x^{\uparrow\downarrow}\) components
[Fig.~\ref{fig:pairing_maps}b--e, third row].
As \(\alpha\) decreases from \(0.20\) to \(0.05\) at fixed
\(V=-0.6\), the \(p_x^{\uparrow\uparrow}\) peak overtakes the
\(d\)-wave peak and remains larger than the other two \(p_x\)
peaks [Fig.~\ref{fig:pairing_maps}b--e, bottom row].

A \(90^\circ\) lattice rotation combined with interchange of the
spin labels relates the momentum distributions of
\(p_x^{\uparrow\uparrow}\) and \(p_y^{\downarrow\downarrow}\),
of \(p_y^{\uparrow\uparrow}\) and \(p_x^{\downarrow\downarrow}\),
and of the two symmetric opposite-spin components
\(p_x^{\uparrow\downarrow}\) and \(p_y^{\uparrow\downarrow}\)
[Supplementary Figs.~\ref{fig:supp_triplet_isotropic}
and~\ref{fig:supp_triplet_anisotropy}].
The enhanced \(p_x^{\uparrow\uparrow}\) response thus has a rotated
\(p_y^{\downarrow\downarrow}\) counterpart. The preferred bond
orientation is \(x\) for spin up and \(y\) for spin down.

The relative peak heights in Fig.~\ref{fig:pairing_maps}b--e
are obtained from the connected equal-time correlations measured
by CPQMC. The normal-state Cooper susceptibility of the
noninteracting bands, defined in Methods under
``Channel decomposition and extended s''
[Eq.~\eqref{eq:Cooper_susceptibility}], provides a qualitative
picture of the phase space available for pairing.
The orthogonal distortions of the two Fermi surfaces
[Fig.~\ref{fig:pairing_maps}a, bottom row] reduce the phase space
available for opposite-spin pairing at \(\bm Q=0\), whereas states
at \(\bm k\) and \(-\bm k\) remain degenerate within each spin band.
In this susceptibility, the \(p_x\) form factor weights relative
momenta in proportion to \(\sin^2 k_x\). For spin-up pairs, varying \(Q_y\)
changes the single-particle energies only through the weak
transverse hopping \(\alpha t\). This weak dependence on \(Q_y\)
is consistent with the ridge in the \(p_x^{\uparrow\uparrow}\)
response [Fig.~\ref{fig:pairing_maps}c, bottom row].
The ridge passes through \(\bm Q=0\) and extends to finite momenta
along \(Q_y\), so it does not by itself identify a unique nonzero
condensation momentum.

\subsection*{Evolution of pairing components}
\label{sec:component_evolution}

\begin{figure}[!tbp]
    \centering
    \includegraphics[width=0.8\linewidth]{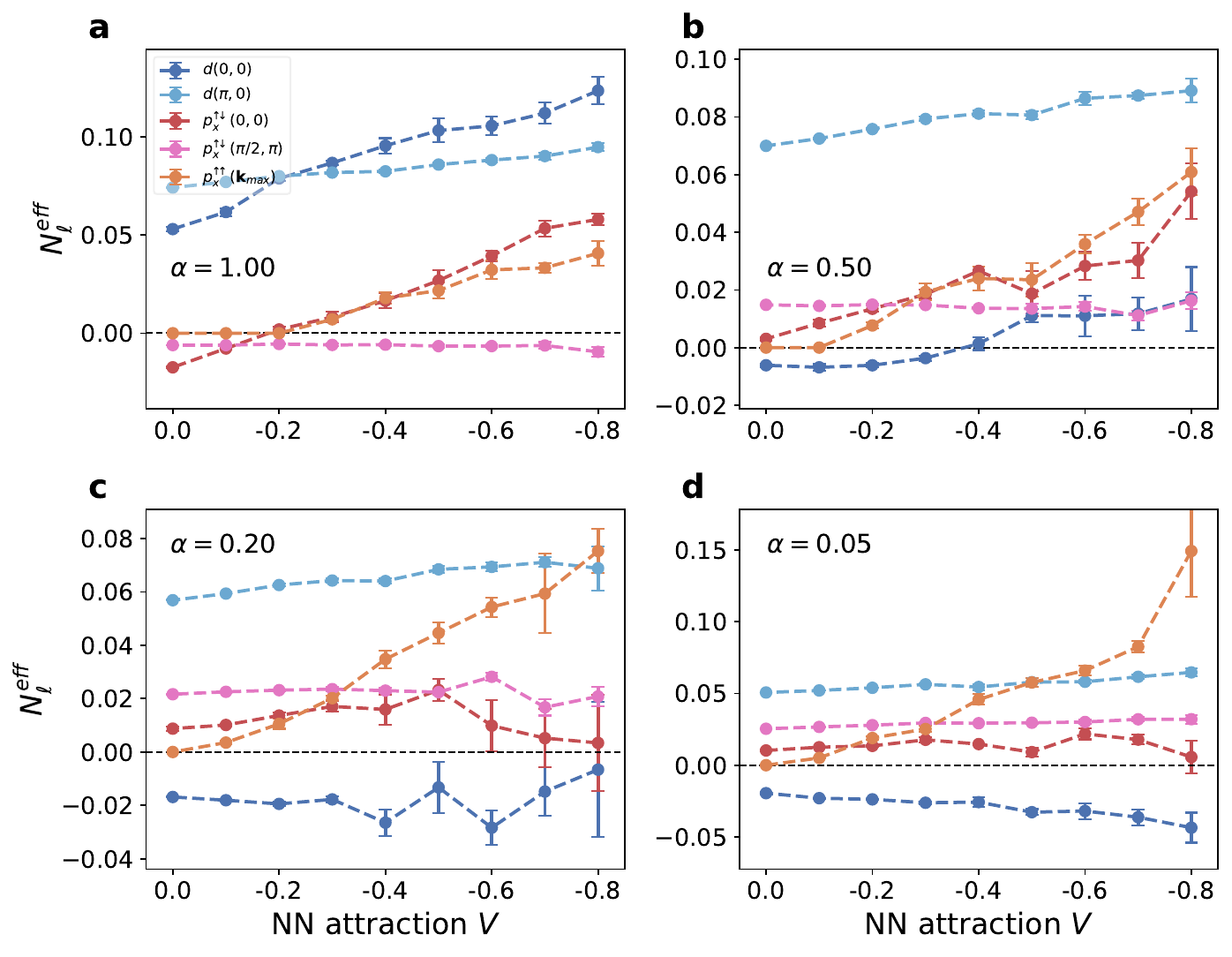}
    \caption{%
    \textbf{Component-resolved pairing correlations versus nearest-neighbour attraction.}
\textbf{a--d}, Connected correlations at \(\alpha=1.00,0.50,0.20,0.05\),
respectively. The curves show the singlet \(d\) response at
\(\bm Q=(0,0)\) and \((\pi,0)\), the symmetric opposite-spin
\(p_x^{\uparrow\downarrow}\) response at \(\bm Q=(0,0)\) and
\((\pi/2,\pi)\), and the equal-spin peak
\(\max_{\bm Q}N^{\rm eff}_{p_x^{\uparrow\uparrow}}(\bm Q)\).
The legend denotes the maximizing pair momentum by \(\bm k_{\max}\).
Error bars show CPQMC statistical uncertainties. Horizontal dashed lines mark zero.
    }
    \label{fig:evolution}
\end{figure}

To disentangle the roles of nearest-neighbour attraction
and hopping anisotropy in the singlet--triplet competition,
we track the connected \(d\)-wave and triplet \(p_x\)-wave
responses as functions of \(V\) at four fixed values
of \(\alpha\) [Fig.~\ref{fig:evolution}].
In the spin-isotropic limit (\(\alpha=1\)), the uniform
\(d\)-wave component \(N_d^{\rm eff}(\Gamma)\) grows more
rapidly with \(|V|\) than the finite-momentum component,
shifting the connected peak from \(X/Y\) at \(V=0\) to
\(\Gamma\) [Fig.~\ref{fig:evolution}a and Supplementary
Fig.~\ref{fig:supp_d_connected_momentum}a--e].
The full structure factor \(N_d^{\rm full}(\bm Q)\) already
peaks at \(\Gamma\) at \(V=0\), and its uniform component
decreases slightly overall with increasing \(|V|\)
[Supplementary Fig.~\ref{fig:supp_d_full_momentum}a,f]. In the lightly doped square-lattice \(t\)--\(t'\)--\(J\) model
with \(t'<0\), short-range singlet correlations also peak at
\(X\) on horizontal bonds and at \(Y\) on vertical bonds,
consistent with a fluctuating plaquette \(d\)-wave
PDW~\cite{Wang2026PlaquettePDW}. The finite-momentum feature is therefore already present
without altermagnetic spin splitting. Nearest-neighbour
attraction changes the relative weights of the uniform
and finite-momentum components of the connected response,
while the full structure factor remains maximal at
\(\Gamma\) in the spin-isotropic limit.
The equal-spin \(p_x^{\uparrow\uparrow}\) peak and the
uniform symmetric opposite-spin \(p_x^{\uparrow\downarrow}\)
response also grow with attraction but remain below the
leading \(d\)-wave response.

Increasing the hopping anisotropy suppresses the uniform
\(d\)-wave response more strongly than its \(X/Y\) counterpart,
making finite-momentum correlations dominant within the
\(d\)-wave channel [Fig.~\ref{fig:evolution}b--d and
Supplementary Fig.~\ref{fig:supp_d_connected_momentum}f].
At strong attraction, the uniform
\(p_x^{\uparrow\downarrow}\) response is also suppressed.
The two triplet components exhibit distinct dependences on
\(|V|\). In all three anisotropic scans, the
\(p_x^{\uparrow\downarrow}\) response at \((\pi/2,\pi)\)
is already positive at \(V=0\), whereas the
\(p_x^{\uparrow\uparrow}\) peak grows from nearly zero
to become the strongest triplet response at strong
anisotropy and attraction
[Fig.~\ref{fig:evolution}b--d].

The competition between singlet and equal-spin triplet
pairing consequently changes with anisotropy.
At \(\alpha=0.50\), the \(p_x^{\uparrow\uparrow}\) peak
remains below the \(d\)-wave response at \(X\) throughout
the scan. The two become comparable near \(V=-0.8\) at
\(\alpha=0.20\), whereas the equal-spin peak already
exceeds the \(d\)-wave response at \(V=-0.6\) for
\(\alpha=0.05\) [Fig.~\ref{fig:evolution}b--d].
This crossover occurs at a smaller \(|V|\) for stronger
anisotropy even when the bandwidth is held fixed
[Supplementary Fig.~\ref{fig:supp_fixed_bandwidth}c,d].
At \(V=-0.8\), only \(p_x^{\uparrow\uparrow}\) among the
three \(p_x\) components overtakes the \(d\)-wave peak as
\(\alpha\) decreases from \(1\) to \(0.05\)
[Supplementary Fig.~\ref{fig:supp_pairing_peak_map}a--d].
Thus, nearest-neighbour attraction strengthens competing
pairing channels, while spin-dependent hopping anisotropy
selectively favours directional equal-spin correlations
over their singlet and opposite-spin competitors.

\subsection*{Real-space and finite-size analysis}
\label{sec:realspace}

\begin{figure*}[t]
    \centering
    \includegraphics[width=\textwidth]{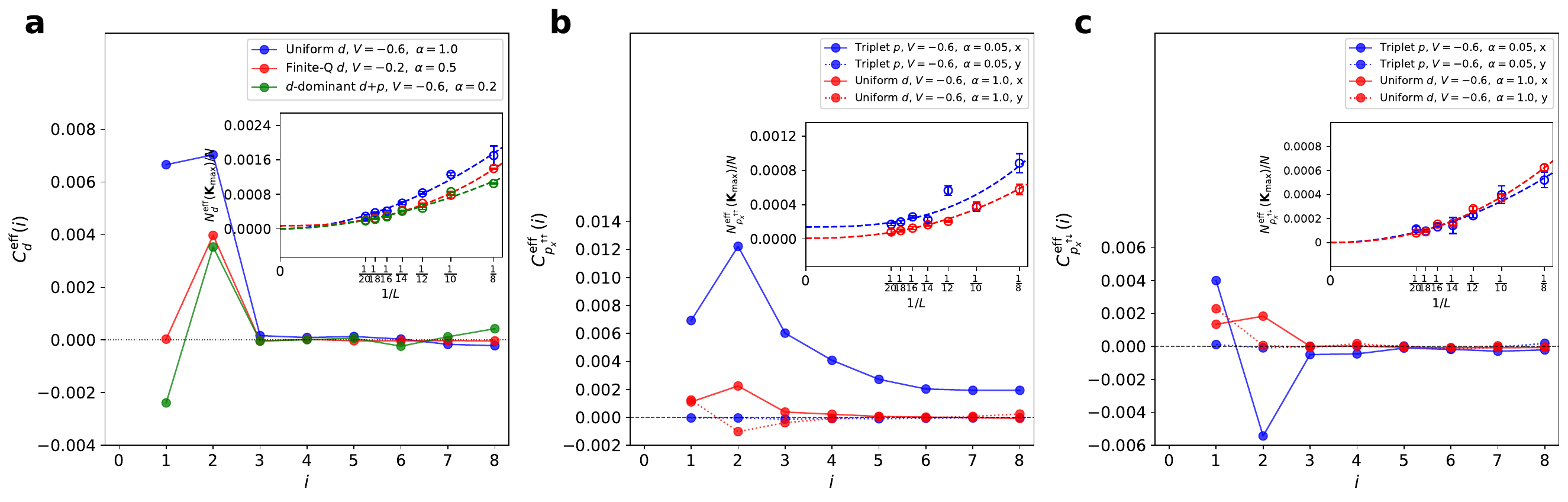}
    \caption{%
    \textbf{Real-space pairing correlations and finite-size trends.}
    \textbf{a}, Connected \(d\)-wave correlations at representative uniform-\(d\), finite-\(\bm Q\) \(d\), and \(d\)-dominant \(d+p\) points.
    \textbf{b,c}, Equal-spin \(p_x^{\uparrow\uparrow}\) and symmetric opposite-spin \(p_x^{\uparrow\downarrow}\) correlations, respectively, at the uniform-\(d\) and equal-spin-\(p\) representative points. Parameters are specified in the legends. The plotted \(i\) labels the pair-operator separation; in \textbf{b,c}, \(x\) and \(y\) specify the separation direction between anchor sites, while the internal form factor remains \(p_x\). Insets show \(N^{\rm eff}_\ell(\bm Q_\ell^\ast)/N\), labelled using
\(\bm k_{\rm max}\) in the plots, versus \(1/L\) for
\(L=8,10,12,14,16,18,20\). Open symbols show finite-size data and
curves are fits. Error bars show CPQMC statistical uncertainties.
Horizontal dashed lines indicate zero correlation.
    }
    \label{fig:realspace}
\end{figure*}

A large momentum-space peak can arise from strong
short-range correlations. To determine whether the enhanced
pairing responses persist over larger distances, we examine
the real-space correlations and the system-size dependence
of their normalized peak weights
\(N_\ell^{\rm eff}(\bm Q_\ell^\ast)/N\)
[Fig.~\ref{fig:realspace}].
Among the three representative \(d\)-wave regimes,
the uniform-\(d\) point exhibits the strongest short-range
correlations [Fig.~\ref{fig:realspace}a].
At larger separations, the correlations decay rapidly
in all three cases.
The finite-size fits yield a small positive intercept
as \(1/L\to0\) for the finite-\(\bm Q\) \(d\)-wave
point, whereas the intercepts for the uniform-\(d\)
and intermediate \(d\)-dominant points lie close to zero.

At fixed \(V=-0.6\), strong hopping anisotropy markedly
extends the spatial range of the equal-spin
\(p_x^{\uparrow\uparrow}\) correlations along \(x\)
[Fig.~\ref{fig:realspace}b].
In the spin-isotropic limit (\(\alpha=1\)), the correlations
decay rapidly along both lattice directions.
At \(\alpha=0.05\), they remain positive along \(x\)
up to the largest separation studied, while remaining
weak along \(y\).
This directional dependence in real space is consistent
with the momentum-space ridge extending along \(Q_y\)
in Fig.~\ref{fig:pairing_maps}c.
The normalized equal-spin peak also extrapolates to
a positive intercept at \(\alpha=0.05\), compared with
a near-zero intercept at \(\alpha=1\).

The symmetric opposite-spin \(p_x^{\uparrow\downarrow}\)
correlations remain predominantly short ranged
[Fig.~\ref{fig:realspace}c].
At \(\alpha=0.05\), they change sign between the first
two separations along \(x\) and rapidly decay towards
zero at larger distances.
The normalized peak extrapolates close to zero at both
\(\alpha=1\) and \(0.05\).
Thus, at strong anisotropy, the spin selectivity of
triplet pairing extends beyond the momentum-space peak
weights to the spatial range of the correlations, with
the equal-spin component remaining more persistent than
its symmetric opposite-spin counterpart.

\subsection*{Spin- and charge-density correlations}
\label{sec:density}

\begin{figure*}[t]
    \centering
    \includegraphics[width=\textwidth]{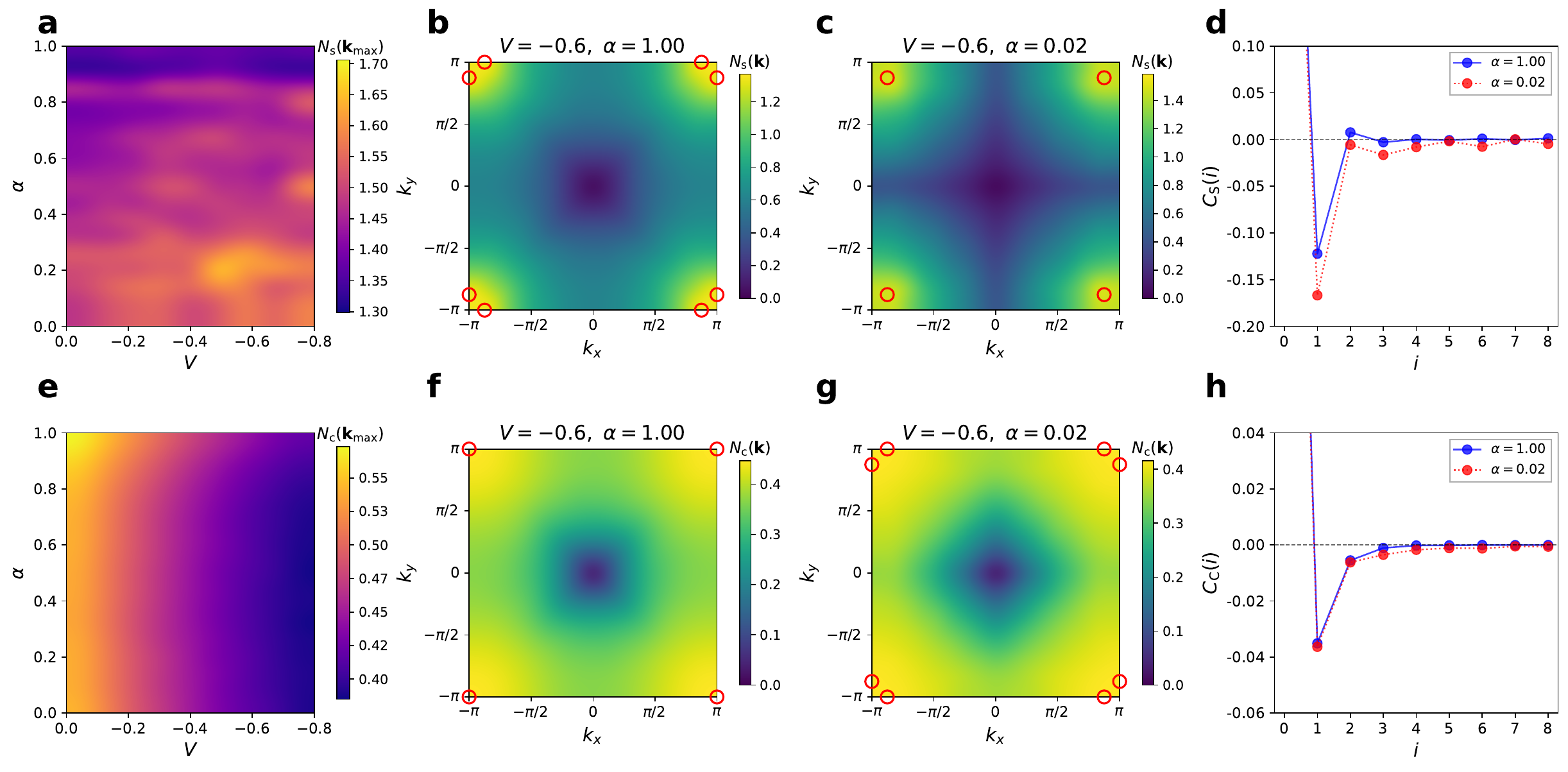}
    \caption{%
    \textbf{Longitudinal spin and connected charge correlations.}
    \textbf{a,e}, Peak values of the longitudinal spin and
    connected charge structure factors,
    \(\max_{\bm k}N_s(\bm k)\) and
    \(\max_{\bm k}N_c(\bm k)\), respectively, in the
    \(V\)--\(\alpha\) plane.
    \textbf{b,c}, Momentum-resolved longitudinal spin
    structure factors \(N_s(\bm k)\) at \(V=-0.6\) for
    \(\alpha=1.00\) and \(0.02\), respectively.
    The spin maxima are displaced from the commensurate
    antiferromagnetic wave vector \(M=(\pi,\pi)\) along
    the axial directions in \textbf{b} and the diagonal
    directions in \textbf{c}.
    \textbf{d}, Corresponding real-space spin correlations
    \(C_s(i)\).
    \textbf{f,g}, Momentum-resolved connected charge
    structure factors \(N_c(\bm k)\) at the same parameters
    as in \textbf{b,c}, respectively.
    \textbf{h}, Corresponding real-space charge correlations
    \(C_c(i)\).
    Open red circles in \textbf{b,c,f,g} mark the maxima
    of the respective structure factors.
    The longitudinal spin and charge fluctuations are
    defined by \(m_i=n_{i\uparrow}-n_{i\downarrow}=2S_i^z\)
    and \(\delta n_i=n_i-\bar n\), respectively, as
    described in Methods.
    Calculations are performed on a \(16\times16\) lattice
    at \(U=3\), \(t=1\) and \(n\simeq0.85\).
    Horizontal dashed lines in \textbf{d,h} indicate zero.
    }
    \label{fig:density}
\end{figure*}

To determine whether the crossover to dominant equal-spin
pairing correlations is accompanied by enhanced spin or
charge modulations, we examine the longitudinal spin and
connected charge structure factors across the same
\(V\)--\(\alpha\) plane [Fig.~\ref{fig:density}].
Here \(\bm k\) denotes the particle--hole momentum transfer.
The longitudinal spin structure factor exhibits larger
peak weights at strong hopping anisotropy and varies
comparatively weakly with \(V\)
[Fig.~\ref{fig:density}a].
At \(V=-0.6\), the spin maxima are already displaced from
the commensurate antiferromagnetic wave vector
\(M=(\pi,\pi)\) in the spin-isotropic limit, consistent
with incommensurate spin-density-wave (iSDW) correlations
[Fig.~\ref{fig:density}b].
Reducing \(\alpha\) from \(1.00\) to \(0.02\) changes the
displacement of these maxima relative to \(M\) from axial
to diagonal and strengthens the nearest-neighbour
longitudinal antiferromagnetic correlation
[Fig.~\ref{fig:density}b--d].

The peak of the connected charge structure factor
decreases overall with increasing \(|V|\) and depends
only weakly on \(\alpha\)
[Fig.~\ref{fig:density}e].
At \(V=-0.6\), the charge response remains broad in
momentum space for both \(\alpha=1.00\) and \(0.02\)
[Fig.~\ref{fig:density}f,g].
The corresponding real-space charge correlations are
negative at nearest-neighbour separation and rapidly
decay towards zero
[Fig.~\ref{fig:density}h].
These results reveal predominantly short-range charge
correlations alongside the incommensurate spin response.

At strong hopping anisotropy, increasing \(|V|\) drives
the equal-spin \(p_x^{\uparrow\uparrow}\) peak above
the competing \(d\)-wave response
[Fig.~\ref{fig:evolution}d].
Over the same range of attraction, the spin peak varies
only modestly, whereas the charge peak decreases
[Fig.~\ref{fig:density}a,e].
The crossover to dominant equal-spin pairing correlations
thus occurs without a corresponding enhancement of
spin- or charge-density-wave correlations.

\section*{Discussion}

Our results show how the same nearest-neighbour attraction can favour
different pairing correlations depending on the spin-dependent band
geometry. The nearest-neighbour attraction supplies attractive
components to multiple bond-pairing channels.
Spin-dependent hopping anisotropy changes their relative
weights, consistent with the reduced momentum matching
of opposite-spin states. Their combined tuning allows
directional equal-spin correlations to overtake a competing
singlet channel that is itself strengthened by the same
attraction near the spin-isotropic limit. In the spin-isotropic limit, increasing the attraction shifts
the maximum of the connected singlet \(d\)-wave response from the
finite-momentum \(X/Y\) points to \(\Gamma\). Strong hopping anisotropy
suppresses uniform opposite-spin pairing and increases the relative
prominence of the finite-momentum \(d\)-wave component. With sufficient
attraction, the symmetry-related equal-spin
\(p_x^{\uparrow\uparrow}\) and \(p_y^{\downarrow\downarrow}\)
peaks overtake the leading \(d\)-wave peak. Real-space correlations
and finite-size trends further indicate that the
\(p_x^{\uparrow\uparrow}\) response is more persistent than its
symmetric opposite-spin counterpart. Although each leading equal-spin
component favours a particular bond orientation, its momentum-space
ridge extends from zero to finite pair momenta. The altermagnetic
band geometry thus selects the internal orientation of the triplet
pairs more sharply than their centre-of-mass momentum.

Earlier studies have identified attraction-enhanced triplet
correlations~\cite{Qu2022TripletNN,Cao2025DominantP,Tan2026OrientedTriplet},
competing finite-momentum and uniform equal-spin pairing
instabilities~\cite{Hu2026PairingInstability} and direction-selective
equal-spin pairing~\cite{Yuan2026DirectionSelective}.
By resolving the singlet \(d\)-wave channel and all six triplet
\(p\)-wave components within the same repulsive-\(U\) many-body
calculation, we establish how this directional selectivity emerges
in competition with both uniform and finite-momentum singlet
correlations. The redistribution of pairing weight occurs against
a background of incommensurate spin correlations already present
in the spin-isotropic system, while charge correlations remain
predominantly short ranged. Frequency-resolved spin susceptibilities
and channel-resolved pairing kernels could clarify the contribution
of magnetic fluctuations to this competition.

A cold-atom realization could use two equally populated hyperfine
states in a square optical lattice with orthogonal preferred hopping
directions~\cite{Feiguin2009Anisotropic}.
State-dependent tunnelling~\cite{Jotzu2015StateDependent},
repulsive onsite interactions in a two-component square-lattice
Fermi gas~\cite{Mazurenko2017FermiHubbard} and attractive intersite
interactions generated by Rydberg dressing in a spin-polarized
lattice Fermi gas~\cite{GuardadoSanchez2021Nonlocal} have been
demonstrated separately. Realizing Eq.~\eqref{eq:model} would
require comparable nearest-neighbour attraction for equal- and
opposite-spin pairs, a net repulsive onsite interaction and control
of longer-range interactions. Comparing orthogonal and parallel
preferred hopping directions for the two spin species at matched
bandwidth would help isolate the role of spin-dependent Fermi-surface
distortions in pairing selection.

We further propose a heterostructure comprising a \(d\)-wave
altermagnetic metal and a high-temperature cuprate superconductor
[Supplementary Fig.~\ref{fig:supp_cuprate_proximity}].
The metallic altermagnet \(\mathrm{KV_2Se_2O}\) is a promising
candidate owing to its strongly anisotropic spin-resolved Fermi
surfaces and the structural compatibility of its
\(\mathrm{V_2O}\) planes with cuprate
\(\mathrm{CuO_2}\) planes~\cite{Jiang2025MetallicAltermagnet}.
Spin-selective scanning tunnelling microscopy has further
revealed evidence of two-dimensional \(d\)-wave altermagnetic
order in the surface layer of
\(\mathrm{KV_2Se_2O}\)~\cite{Wang2026AtomicScale}.
Interfacial hybridization has been predicted to transfer
altermagnetic spin splitting to an adjacent
layer~\cite{Zhu2026AMProximity}, and an altermagnetic proximity
effect has been reported in \(\mathrm{PtTe_2/CrSb}\)
heterostructures~\cite{Li2026AltermagneticProximity}.
Experiments on cuprate--manganite interfaces have also revealed
magnetic and orbital reconstruction in the interfacial
\(\mathrm{CuO_2}\) layer
~\cite{Chakhalian2007Orbital,Sarkar2024Composite}.
If the interfacial cuprate states acquire a spin splitting of
\(d_{x^2-y^2}\) symmetry and retain sufficient effective
nearest-neighbour attraction, our results suggest that
directional equal-spin \(p\)-wave correlations could become
competitive with the intrinsic singlet \(d\)-wave correlations
near the interface.

A distinctive test of this proposal would be to determine whether
the preferred pairing direction interchanges between the two
equal-spin sectors. Motivated by observations of equal-spin
Andreev reflection in cuprate-based magnetic
junctions~\cite{Visani2012EqualSpin}, spin-resolved Andreev
spectroscopy along orthogonal in-plane directions could probe
this selectivity. Because the altermagnetic electrode itself can generate
orientation-dependent Andreev reflection
~\cite{Papaj2023Andreev}, a useful control would compare
junctions with altermagnetic and nonmagnetic overlayers
under otherwise similar interfacial conditions.
At fixed crystal orientation, reversing the analysed spin
projection would further test whether the preferred
in-plane direction follows the spin sector. Orientation-dependent Josephson transport
could provide a complementary
test~\cite{Ouassou2023Josephson,Cheng2024OrientationJosephson,
Zhao2025Orientation}.
Relating these observables to the pairing correlations requires
an explicit interface model incorporating orbital hybridization,
possible spin--sublattice locking~\cite{zylh-rqxl} and interfacial
spin--orbit coupling~\cite{Mironov2026Hybrid}.
Such heterostructures could provide a field-free route to
controlling the spin and spatial symmetry of pairing correlations
at the surface of a strongly correlated superconductor.

\section*{Methods}

The Hamiltonian and spin-dependent hopping pattern are defined in
Eq.~\eqref{eq:model}. Unless otherwise stated, calculations use
\(U=3\), \(n\simeq0.85\), and \(L=16\), with \(t=1\) setting the
energy scale. Finite-size trends are examined on
\(L=8,10,12,14,16,18,20\) lattices, with \(N=L^2\) sites.

\subsection*{Constrained-path quantum Monte Carlo}

We use constrained-path quantum Monte Carlo (CPQMC)~\cite{Zhang1995ConstrainedPath,Zhang1997ConstrainedPath,Nguyen2014CPMC} to sample the normalized imaginary-time projection
\begin{equation}
\lvert\Psi(\tau)\rangle =
\frac{\mathrm{e}^{-\tau H}\lvert\Psi_T\rangle}
{\bigl\lVert\mathrm{e}^{-\tau H}\lvert\Psi_T\rangle\bigr\rVert}.
\label{eq:cpqmc_projection}
\end{equation}
As \(\tau\to\infty\), \(\lvert\Psi(\tau)\rangle\) approaches the ground state provided that the trial state \(\lvert\Psi_T\rangle\) has nonzero overlap with it.

Writing \(H=K+H_{\mathrm{int}}\), we factorize the short-time propagator using a symmetric second-order Trotter--Suzuki decomposition~\cite{Trotter1959Product,Suzuki1976Generalized},
\[
\mathrm{e}^{-\Delta\tau H} =
\mathrm{e}^{-\Delta\tau K/2}
\mathrm{e}^{-\Delta\tau H_{\mathrm{int}}}
\mathrm{e}^{-\Delta\tau K/2}
+\mathcal{O}\bigl((\Delta\tau)^3\bigr).
\]
Here \(K\) describes spin-dependent hopping. We decouple the onsite repulsion and nearest-neighbour attraction in \(H_{\mathrm{int}}\) using a Hubbard--Stratonovich transformation~\cite{Hubbard1959Calculation}, retaining all four spin combinations on each bond. Each sampled auxiliary-field configuration defines one-body propagators that act on an ensemble of weighted Slater determinants (walkers).

To control the fermion sign problem, we retain only walkers \(\lvert\phi_w\rangle\) satisfying
\begin{equation}
\langle\Psi_T\vert\phi_w\rangle>0.
\label{eq:cpqmc_constraint}
\end{equation}
This constraint uses the trial state to approximate the nodal boundary in determinant space and can therefore introduce a systematic bias~\cite{Zhang1997ConstrainedPath,LeBlanc2015Benchmark}.

\subsection*{Trial state and simulation parameters}

For each lattice size \(L\) and hopping ratio \(\alpha\), we construct \(\lvert\Psi_T\rangle\) by filling the \(N_\sigma\) lowest-energy orbitals \(\varphi_{m\sigma}\) of \(K\) in each spin sector,
\[
\lvert\Psi_T\rangle =
\prod_{\sigma=\uparrow,\downarrow}
\prod_{m=1}^{N_\sigma}
d^\dagger_{m\sigma}\lvert 0\rangle,
\qquad
d^\dagger_{m\sigma}=\sum_i\varphi_{m\sigma}(i)c^\dagger_{i\sigma}.
\]
The resulting product of two Slater determinants retains the hopping anisotropy and contains no explicit pairing field. We choose \(N_\uparrow=N_\downarrow\) such that \(n=2N_\uparrow/L^2\simeq0.85\).

Following our earlier work~\cite{Cao2024ExoticBoseMetal}, we use \(1{,}000\) walkers and a time step \(t\Delta\tau=0.02\). Each run comprises 10 blocks for equilibration, 3 for growth estimation and 10 for measurements, with 320 steps per block. We reorthonormalize the occupied orbitals every 10 steps and apply population control every 10 steps during equilibration and every 20 steps during measurement.

We measure the energy every 40 steps using the mixed estimator and evaluate pairing and density correlations by back-propagation over 40 steps (\(t\tau_{\mathrm{BP}}=0.8\))~\cite{Zhang1997ConstrainedPath}. For the full four-point functions, we average Wick contractions over walkers. For the disconnected pairing contribution, we first average the interacting one-body density matrices within each measurement block and then form the Wick products.

Error bars reflect the variation among measurement blocks and exclude systematic errors from the constraint, time discretization, finite projection and back-propagation times, and finite walker population.

\noindent\textit{Benchmarks for repulsive interactions.}
On a \(4\times4\) Hubbard lattice with \(U/t=4\) and \(N_\uparrow=N_\downarrow=5\), the CPQMC estimate of the real-space \(d\)-wave pair correlation, \(D_{2d}(2,1)=0.0246(2)\), agrees within statistical uncertainty with the exact-diagonalization result of \(0.02453\)~\cite{Zhang1997ConstrainedPath}. Liu et~al.~\cite{Liu2026AltermagneticDoping} also found close agreement between the two methods for the connected \(d_{x^2-y^2}\)-wave pair correlation across a range of spin-dependent hopping anisotropies.

\subsection*{Pairing operators and correlations}

For spatial channel \(\ell\) and spin sector \(\mu\), the locally
normalized pair operator is
\begin{equation}
\widehat\Delta^{\dagger}_{\ell\mu}(i)
=
\frac{1}{\sqrt{z_\ell}}
\sum_{\delta\in\mathcal B_\ell}
f_\ell(\delta)P^{\dagger}_\mu(i,\delta),
\qquad
z_\ell=\sum_{\delta\in\mathcal B_\ell}|f_\ell(\delta)|^2.
\label{eq:pair_operator}
\end{equation}
Here \(i\) labels the anchor site of the bond superposition and
\(\mathcal B_\ell\) is the corresponding bond set. The spin-singlet
and triplet operators are
\begin{equation}
\begin{aligned}
P^{\dagger}_{\mathrm s}(i,\delta)
&=
\frac{c^{\dagger}_{i\uparrow}c^{\dagger}_{i+\delta,\downarrow}
-c^{\dagger}_{i\downarrow}c^{\dagger}_{i+\delta,\uparrow}}{\sqrt{2}},\\
P^{\dagger}_{\mathrm t0}(i,\delta)
&=
\frac{c^{\dagger}_{i\uparrow}c^{\dagger}_{i+\delta,\downarrow}
+c^{\dagger}_{i\downarrow}c^{\dagger}_{i+\delta,\uparrow}}{\sqrt{2}},\\
P^{\dagger}_{\mathrm t+}(i,\delta)
&=c^{\dagger}_{i\uparrow}c^{\dagger}_{i+\delta,\uparrow},\\
P^{\dagger}_{\mathrm t-}(i,\delta)
&=c^{\dagger}_{i\downarrow}c^{\dagger}_{i+\delta,\downarrow}.
\end{aligned}
\label{eq:spin_pair_operators}
\end{equation}
The labels \(\mathrm t0,\mathrm t+,\mathrm t-\) denote the symmetric
opposite-spin, equal-spin-up, and equal-spin-down triplet components,
respectively. Singlet operators are combined with even form factors,
and triplet operators with odd form factors.

For the ordered NN bond set
\(\mathcal B_{\rm NN}=(\hat x,-\hat x,\hat y,-\hat y)\),
\begin{equation}
\begin{aligned}
f_{s'}&=(1,1,1,1),& f_d&=(1,1,-1,-1),\\
f_{p_x}&=(1,-1,0,0),& f_{p_y}&=(0,0,1,-1).
\end{aligned}
\label{eq:NN_form_factors}
\end{equation}
The singlet \(d_{xy}\) channel uses diagonal bonds
\(\mathcal B_{d_{xy}}=(\hat x+\hat y,-\hat x-\hat y,
-\hat x+\hat y,\hat x-\hat y)\) with
\(f_{d_{xy}}=(1,1,-1,-1)\).
Thus, \(z_{s'}=z_d=z_{d_{xy}}=4\) and
\(z_{p_x}=z_{p_y}=2\). The factors \(1/z_\ell\) are included in
both the full correlations and their bubble contributions; comparisons
between channels use this fixed normalization convention.

The translation-averaged real-space correlation and its connected
contribution are
\begin{align}
C_{\ell\mu}(\bm R)
&=\frac{1}{N}\sum_i
\left\langle
\widehat\Delta^{\dagger}_{\ell\mu}(i+\bm R)
\widehat\Delta_{\ell\mu}(i)
\right\rangle,
\label{eq:realspace_pair_correlation}\\
C^{\rm eff}_{\ell\mu}(\bm R)
&=C_{\ell\mu}(\bm R)-C^{\rm bubble}_{\ell\mu}(\bm R).
\label{eq:bubble_subtraction}
\end{align}
The displacement \(\bm R\) is measured between anchor sites. The
\(x\)- and \(y\)-resolved real-space curves therefore refer to
the separation direction for a fixed internal form factor.
With this anchor-site Fourier convention, the contributions of the two
oppositely directed \(x\) bonds cancel for the singlet operators at
\(X=(\pi,0)\), and those of the two \(y\) bonds cancel at \(Y=(0,\pi)\).
The \(d\) and extended-\(s\) operators thus have identical
autocorrelations at these two momenta.
For a number-conserving state, the normal Wick contribution is constructed
from the one-body density matrix \(\rho_{ac}=\langle c_a^\dagger c_c\rangle\),
where the indices include site and spin:
\begin{equation}
\left\langle c_a^\dagger c_b^\dagger c_d c_c\right\rangle_{\rm bubble}
=\rho_{ac}\rho_{bd}-\rho_{ad}\rho_{bc}.
\label{eq:normal_Wick_contribution}
\end{equation}
The same spin projection, form factors, and normalization are applied
to both terms in Eq.~\eqref{eq:bubble_subtraction}. The one-body
matrices are measured in the interacting calculation, rather than
replaced by their noninteracting values.
The full four-point function is averaged over walker-level contractions,
whereas the bubble is constructed from the one-body matrices averaged
within each measurement block. Because this latter operation is nonlinear,
finite-block bias is distinct from the statistical uncertainty estimated
across blocks, and block length is a separate convergence parameter.

Fourier transformation gives the momentum-resolved quantity defined in
Eq.~\eqref{eq:pair_momentum}. For the real, inversion-symmetric
correlations considered here, the implementation uses the equivalent
cosine transform. The peak weights and their ratios in the main text use
these normalized connected correlations.

\subsection*{Channel decomposition and extended s}

The NN interaction generates the momentum-space scattering kernel
\begin{equation}
V_{\rm NN}(\bm k,\bm k')
=2V\left[\cos(k_x-k_x')+\cos(k_y-k_y')\right].
\label{eq:NN_Cooper_kernel}
\end{equation}
Using the lattice harmonics
\begin{equation}
\begin{aligned}
\phi_{s'}(\bm k)&=\cos k_x+\cos k_y,&
\phi_d(\bm k)&=\cos k_x-\cos k_y,\\
\phi_{p_x}(\bm k)&=\sin k_x,&
\phi_{p_y}(\bm k)&=\sin k_y,
\end{aligned}
\label{eq:lattice_harmonics}
\end{equation}
its decomposition is
\begin{equation}
\begin{aligned}
V_{\rm NN}(\bm k,\bm k')
={}&V\left[\phi_{s'}(\bm k)\phi_{s'}(\bm k')
+\phi_d(\bm k)\phi_d(\bm k')\right]\\
&+2V\left[\phi_{p_x}(\bm k)\phi_{p_x}(\bm k')
+\phi_{p_y}(\bm k)\phi_{p_y}(\bm k')\right].
\end{aligned}
\label{eq:NN_channel_decomposition}
\end{equation}
The Brillouin-zone averages of \(|\phi_{s'}|^2\) and
\(|\phi_d|^2\) are unity, whereas those of
\(|\phi_{p_x}|^2\) and \(|\phi_{p_y}|^2\) are \(1/2\).
With unit-normalized harmonics
\(\varphi_{s'}=\phi_{s'}\), \(\varphi_d=\phi_d\), and
\(\varphi_{p_x,p_y}=\sqrt{2}\phi_{p_x,p_y}\), all four terms carry
coefficient \(V\). The factor \(2\) in the odd-parity terms therefore
does not imply a stronger bare attraction. For \(V<0\), all four
bond channels have attractive components, but their many-body responses
need not be equal.

For a kinematic reference, the normal-state Cooper susceptibility is
obtained by summing products of noninteracting Green functions, as in
our previous channel-resolved analysis~\cite{Tan2026OrientedTriplet}:
\begin{equation}
\Pi^{0,\sigma\sigma'}_\ell(\bm Q)
=
\frac{1}{N}\sum_{\bm k}|\varphi_\ell(\bm k)|^2
\frac{1-n_{\rm F}(a_{\bm k})-n_{\rm F}(b_{\bm k})}
{a_{\bm k}+b_{\bm k}},
\label{eq:Cooper_susceptibility}
\end{equation}
where \(a_{\bm k}=\xi^0_\sigma(\bm k+\bm Q/2)\),
\(b_{\bm k}=\xi^0_{\sigma'}(-\bm k+\bm Q/2)\), and
\(n_{\rm F}(E)=[\exp(E/T)+1]^{-1}\), with \(k_{\rm B}=1\).
Here \(\bm k\) is a relative-momentum variable, \(\bm Q\) is the
total pair momentum, and \(T\) is a regulator for this reference
susceptibility, not a simulation temperature.
The dispersions are
\begin{equation}
\begin{aligned}
\xi^0_\uparrow(\bm k)&=-2t\cos k_x-2\alpha t\cos k_y-\mu_0,\\
\xi^0_\downarrow(\bm k)&=-2\alpha t\cos k_x-2t\cos k_y-\mu_0,
\end{aligned}
\label{eq:reference_spin_dispersions}
\end{equation}
where \(\mu_0\) fixes the filling of the noninteracting reference
system. The fraction in Eq.~\eqref{eq:Cooper_susceptibility} is
understood by continuity when its denominator vanishes.

The dispersions in Eq.~\eqref{eq:reference_spin_dispersions} give
\(\xi^0_\uparrow(\bm k)-\xi^0_\downarrow(\bm k)
=-2t(1-\alpha)(\cos k_x-\cos k_y)\).
Equation~\eqref{eq:Cooper_susceptibility} uses relative-momentum harmonics
to illustrate the phase space available for pairing. At finite \(\bm Q\),
the site-anchored bond operators used in CPQMC also carry bond-dependent
geometric factors. The connected correlations reported here are evaluated
directly with those operators.

The distinction between low-energy pairing weight and local bond
correlations is particularly important for the \(s'\) channel.
In the spin-isotropic noninteracting reference system,
\begin{equation}
\xi^0(\bm k)=-2t\phi_{s'}(\bm k)-\mu_0,
\qquad
\phi_{s'}(\bm k)=-\frac{\xi^0(\bm k)+\mu_0}{2t}.
\label{eq:isotropic_dispersion}
\end{equation}
Thus, setting \(\xi^0(\bm k_{\rm F})=0\) gives
\begin{equation}
\phi_{s'}(\bm k_{\rm F})=-\frac{\mu_0}{2t}.
\label{eq:sprime_on_FS}
\end{equation}
At half filling, particle--hole symmetry of this reference band gives
\(\mu_0=0\), so the \(s'\) harmonic vanishes on its Fermi surface.
This matters because, at \(\bm Q=0\) and \(\alpha=1\),
Eq.~\eqref{eq:Cooper_susceptibility} reduces to
\begin{equation}
\Pi^0_\ell(\bm 0)
=\frac{1}{N}\sum_{\bm k}|\varphi_\ell(\bm k)|^2
\frac{\tanh[\xi^0(\bm k)/(2T)]}{2\xi^0(\bm k)}.
\label{eq:isotropic_Cooper_weight}
\end{equation}
For \(s'\) at \(\mu_0=0\), its form-factor weight is proportional
to \([\xi^0(\bm k)]^2\), suppressing the low-energy contribution.
The \(d\) harmonic remains nonzero on the antinodal portions of
the Fermi surface. At finite doping, the \(s'\) Fermi-surface
weight is nonzero; these reference-band identities explain a
difference in low-energy weighting but do not establish the absence
of \(s'\) pairing in the interacting system.

The equal-time correlations also include short-distance contributions
not restricted to the Fermi surface. Resolving the normalized
correlator into bonds gives
\begin{equation}
C^{\rm eff}_{\ell\mu}(\bm R)
=\frac{1}{z_\ell}
\sum_{\delta,\delta'\in\mathcal B_\ell}
f_\ell(\delta)f_\ell^*(\delta')
\mathcal C^{\rm eff}_{\mu;\delta,\delta'}(\bm R),
\label{eq:bond_resolved_correlation}
\end{equation}
where \(\mathcal C^{\rm eff}_{\mu;\delta,\delta'}\) is the connected
correlation between individual bond-pair operators, averaged over
anchor sites. Same-orientation terms enter the \(s'\) and \(d\)
projections with identical weights, whereas cross terms between
\(x\)- and \(y\)-oriented bonds enter with opposite signs.
Positive cross-orientation contributions can enhance \(s'\)
relative to \(d\), but this is not guaranteed by the form-factor
signs alone. Moreover, an \(\bm R=0\) contribution is momentum
independent, and a small set of short-distance contributions produces
a smooth trigonometric background. A large integrated vertex can
therefore reflect strong local correlations without demonstrating
long-range pair coherence.

Supplementary Fig.~\ref{fig:supp_singlet_distance_filter}a,b shows the real-space
\(d\)- and \(s'\)-wave correlations, while
Supplementary Fig.~\ref{fig:supp_singlet_distance_filter}c--g examines their distance-filtered
contributions. The substantial short-distance weight in the
\(s'\) response is consistent with its broad momentum distribution
[Supplementary Fig.~\ref{fig:supp_extended_s_momentum}]. The absolute-valued \(d\)-wave
diagnostic in Supplementary Fig.~\ref{fig:supp_singlet_distance_filter}c--g measures
correlation magnitudes rather than a signed pairing vertex and
cannot be directly compared with a signed \(s'\) sum to rank
coherent pairing strengths. These diagnostics do not by themselves
establish or exclude long-range \(s'\) order.
The \(d_{xy}\) response remains weak
[Supplementary Fig.~\ref{fig:supp_dxy_momentum}]. Accordingly, the numerical
vertices are interpreted together with their momentum structure
and distance dependence; finite-size trends are assessed separately
where size-dependent results are available.

\subsection*{Spin and charge correlations}

The electronic density fluctuations and longitudinal magnetization
are defined as \(\delta n_i=n_i-\bar n\) and
\(m_i=n_{i\uparrow}-n_{i\downarrow}=2S_i^z\), where
\(n_i=n_{i\uparrow}+n_{i\downarrow}\) and \(\bar n=N_e/N\).
Their real-space correlations are
\begin{equation}
C_c(i,j)=\langle\delta n_i\delta n_j\rangle,
\qquad
C_s(i,j)=\langle m_i m_j\rangle.
\label{eq:realspace_density_correlations}
\end{equation}
The corresponding structure factors are
\begin{align}
N_c(\bm k)
&=\frac{1}{N}\sum_{i,j}
\mathrm e^{\mathrm i\bm k\cdot(\bm r_i-\bm r_j)}C_c(i,j),
\label{eq:charge_structure_factor}\\
N_s(\bm k)
&=\frac{1}{N}\sum_{i,j}
\mathrm e^{\mathrm i\bm k\cdot(\bm r_i-\bm r_j)}C_s(i,j).
\label{eq:spin_structure_factor}
\end{align}
Subtracting the mean density removes the uniform background,
giving \(N_c(\bm 0)=0\) at fixed total particle number.
Negative real-space charge correlations describe anticorrelated
density fluctuations. The spin observable is
\(m_i=n_{i\uparrow}-n_{i\downarrow}=2S_i^z\), so that
\(C_s(i,j)=4\langle S_i^zS_j^z\rangle\).
Consequently, \(N_s(\bm k)\) is four times the conventional
longitudinal spin structure factor. This factor reflects the
normalization of the local spin observable; transverse spin
components are not included, and no equivalence between
longitudinal and transverse correlations is assumed for
\(\alpha\ne1\).

\textbf{Acknowledgements} This work is supported by the Research Foundation of Yanshan University under Grant No.~8190448. Z.C. acknowledges support from China Postdoctoral Science Foundation (2025M783397). H.K.T acknowledges support from  the Shenzhen Fundamental Research Program (No.~JCYJ20250604145655074) and Shenzhen Key Laboratory of Advanced Functional Carbon Materials Research and Comprehensive Application~(No.~ZDSYS20220527171407017). T.Y. acknowledges support from Natural Science Foundation of Heilongjiang Province~(No.~YQ2023A004). H.G. acknowledges support from the NSFC grant No. 12574249. M.Z. was supported by the National Natural Science Foundation of China (NSFC) under Grant Nos. 12504172, and the Talent Fund of Beijing Jiaotong University. \\
\textbf{Competing interests} The authors declare no competing interests. \\
\textbf{Consent to participate} All authors agreed with the content.\\
\textbf{Consent for publication} All gave explicit consent to submit.\\
\textbf{Availability of data and materials} The data that support the plots in this paper and other findings of this study are available from the corresponding authors on reasonable request.\\
\textbf{Code availability} The code that supports the plots in this paper is available from the corresponding authors on reasonable request.\\ 
\textbf{Authors' contributions}  S.T., H.-K.T. and Z.C. conceived the study, oversaw the data analysis, and wrote the manuscript.
Z.C. developed and optimized the quantum Monte Carlo codes under the supervision of H.-K.T.
J.S. and Z.L. obtained and analysed the data under the supervision of Z.C. and S.T.
All authors interpreted the results.

\bibliography{ref.bib}

@article{Monthoux2007Superconductivity,
  author = {Monthoux, Philippe and Pines, David and Lonzarich, Gilbert G.},
  title = {Superconductivity without Phonons},
  journal = {Nature},
  volume = {450},
  pages = {1177--1183},
  year = {2007},
  doi = {10.1038/nature06480}
}

@article{Moriya2003Spin,
  author = {Moriya, T. and Ueda, K.},
  title = {Antiferromagnetic spin fluctuation and superconductivity},
  journal = {Reports on Progress in Physics},
  volume = {66},
  number = {8},
  pages = {1299--1341},
  year = {2003},
  doi = {10.1088/0034-4885/66/8/202}
}

@article{Smejkal2022Beyond,
  author = {{\v{S}}mejkal, Libor and Sinova, Jairo and Jungwirth, Tom{\'a}{\v{s}}},
  title = {Beyond Conventional Ferromagnetism and Antiferromagnetism: A Phase with Nonrelativistic Spin and Crystal Rotation Symmetry},
  journal = {Physical Review X},
  volume = {12},
  number = {3},
  pages = {031042},
  year = {2022},
  doi = {10.1103/PhysRevX.12.031042}
}

@article{Smejkal2022Emerging,
  author = {{\v{S}}mejkal, Libor and Sinova, Jairo and Jungwirth, Tom{\'a}{\v{s}}},
  title = {Emerging Research Landscape of Altermagnetism},
  journal = {Physical Review X},
  volume = {12},
  number = {4},
  pages = {040501},
  year = {2022},
  doi = {10.1103/PhysRevX.12.040501}
}

@article{Jungwirth2025Altermagnetism,
  author = {Jungwirth, Tom{\'a}{\v{s}} and Fernandes, Rafael M. and Fradkin, Eduardo and MacDonald, Allan H. and Sinova, Jairo and {\v{S}}mejkal, Libor},
  title = {Altermagnetism: An Unconventional Spin-Ordered Phase of Matter},
  journal = {Newton},
  volume = {1},
  number = {6},
  pages = {100162},
  year = {2025},
  doi = {10.1016/j.newton.2025.100162}
}

@article{Bai2024Altermagnetism,
  author = {Bai, Ling and Feng, Wanxiang and Liu, Siyuan and {\v{S}}mejkal, Libor and Mokrousov, Yuriy and Yao, Yugui},
  title = {Altermagnetism: Exploring New Frontiers in Magnetism and Spintronics},
  journal = {Advanced Functional Materials},
  volume = {34},
  number = {49},
  pages = {2409327},
  year = {2024},
  doi = {10.1002/adfm.202409327}
}

@article{McClarty2024Landau,
  author = {McClarty, Paul A. and Rau, Jeffrey G.},
  title = {Landau Theory of Altermagnetism},
  journal = {Physical Review Letters},
  volume = {132},
  number = {17},
  pages = {176702},
  year = {2024},
  doi = {10.1103/PhysRevLett.132.176702}
}

@article{Hayami2019Momentum,
  author = {Hayami, Satoru and Yanagi, Yuki and Kusunose, Hiroaki},
  title = {Momentum-Dependent Spin Splitting by Collinear Antiferromagnetic Ordering},
  journal = {Journal of the Physical Society of Japan},
  volume = {88},
  number = {12},
  pages = {123702},
  year = {2019},
  doi = {10.7566/JPSJ.88.123702}
}

@article{Roig2024Minimal,
  author = {Roig, Merc{\`e} and Kreisel, Andreas and Yu, Yue and Andersen, Brian M. and Agterberg, Daniel F.},
  title = {Minimal Models for Altermagnetism},
  journal = {Physical Review B},
  volume = {110},
  number = {14},
  pages = {144412},
  year = {2024},
  doi = {10.1103/PhysRevB.110.144412}
}

@article{krempasky2024kramers,
  author = {Krempask{\'y}, J. and {\v{S}}mejkal, L. and D'Souza, S. W. and Hajlaoui, M. and Springholz, G. and Uhl{\'i}{\v{r}}ov{\'a}, K. and Alarab, F. and Constantinou, P. C. and Strocov, V. and Usanov, D. and Pudelko, W. R. and Gonz{\'a}lez-Hern{\'a}ndez, R. and Birk Hellenes, A. and Jansa, Z. and Reichlov{\'a}, H. and {\v{S}}ob{\'a}{\v{n}}, Z. and Gonzalez Betancourt, R. D. and Wadley, P. and Sinova, J. and Kriegner, D. and Min{\'a}r, J. and Dil, J. H. and Jungwirth, T.},
  title = {Altermagnetic Lifting of {Kramers} Spin Degeneracy},
  journal = {Nature},
  volume = {626},
  number = {7999},
  pages = {517--522},
  year = {2024},
  doi = {10.1038/s41586-023-06907-7}
}

@article{reimers2024crsb_natcomm,
  author = {Reimers, Sonka and Odenbreit, Lukas and {\v{S}}mejkal, Libor and Strocov, Vladimir N. and Constantinou, Procopios and Hellenes, Anna B. and Jaeschke Ubiergo, Rodrigo and Campos, Warlley H. and Bharadwaj, Venkata K. and Chakraborty, Atasi and Denneulin, Thibaud and Shi, Wen and Dunin-Borkowski, Rafal E. and Das, Suvadip and Kl{\"a}ui, Mathias and Sinova, Jairo and Jourdan, Martin},
  title = {Direct Observation of Altermagnetic Band Splitting in {CrSb} Thin Films},
  journal = {Nature Communications},
  volume = {15},
  number = {1},
  pages = {2116},
  year = {2024},
  doi = {10.1038/s41467-024-46476-5}
}

@article{Lee2006Doping,
  author = {Lee, Patrick A. and Nagaosa, Naoto and Wen, Xiao-Gang},
  title = {Doping a {Mott} Insulator: Physics of High-Temperature Superconductivity},
  journal = {Reviews of Modern Physics},
  volume = {78},
  pages = {17--85},
  year = {2006},
  doi = {10.1103/RevModPhys.78.17}
}

@article{Scalapino1995Case,
  author = {Scalapino, Douglas J.},
  title = {The Case for {$d_{x^2-y^2}$} Pairing in the Cuprate Superconductors},
  journal = {Physics Reports},
  volume = {250},
  number = {6},
  pages = {329--365},
  year = {1995},
  doi = {10.1016/0370-1573(94)00086-I}
}

@article{Maier2005Systematic,
  author = {Maier, T. A. and Jarrell, M. and Schulthess, T. C. and Kent, P. R. C. and White, J. B.},
  title = {Systematic Study of {$d$}-Wave Superconductivity in the {2D} Repulsive {Hubbard} Model},
  journal = {Physical Review Letters},
  volume = {95},
  number = {23},
  pages = {237001},
  year = {2005},
  doi = {10.1103/PhysRevLett.95.237001}
}

@article{Zheng2017Stripe,
  author = {Zheng, Bo-Xiao and Chung, Chia-Min and Corboz, Philippe and Ehlers, Georg and Qin, Ming-Pu and Noack, Reinhard M. and Shi, Hao and White, Steven R. and Zhang, Shiwei and Chan, Garnet Kin-Lic},
  title = {Stripe Order in the Underdoped Region of the Two-Dimensional {Hubbard} Model},
  journal = {Science},
  volume = {358},
  number = {6367},
  pages = {1155--1160},
  year = {2017},
  doi = {10.1126/science.aam7127}
}

@article{Qin2020Absence,
  author = {Qin, Mingpu and Chung, Chia-Min and Shi, Hao and Vitali, Ettore and Hubig, Claudius and Schollw{\"o}ck, Ulrich and White, Steven R. and Zhang, Shiwei},
  title = {Absence of Superconductivity in the Pure Two-Dimensional {Hubbard} Model},
  journal = {Physical Review X},
  volume = {10},
  pages = {031016},
  year = {2020},
  doi = {10.1103/PhysRevX.10.031016}
}

@article{Jiang2019Superconductivity,
  author = {Jiang, Hong-Chen and Devereaux, Thomas P.},
  title = {Superconductivity in the Doped {Hubbard} Model and Its Interplay with Next-Nearest Hopping {$t'$}},
  journal = {Science},
  volume = {365},
  number = {6460},
  pages = {1424--1428},
  year = {2019},
  doi = {10.1126/science.aal5304}
}

@article{Xu2024Coexistence,
  author = {Xu, Hao and Chung, Chia-Min and Qin, Mingpu and Schollw{\"o}ck, Ulrich and White, Steven R. and Zhang, Shiwei},
  title = {Coexistence of Superconductivity with Partially Filled Stripes in the {Hubbard} Model},
  journal = {Science},
  volume = {384},
  number = {6696},
  pages = {eadh7691},
  year = {2024},
  doi = {10.1126/science.adh7691}
}

@article{Chen2021NearNeighborAttraction,
  author = {Chen, Zhuoyu and Wang, Yao and Rebec, Slavko N. and Jia, Tao and Hashimoto, Makoto and Lu, Donghui and Moritz, Brian and Moore, Robert G. and Devereaux, Thomas P. and Shen, Zhi-Xun},
  title = {Anomalously strong near-neighbor attraction in doped {1D} cuprate chains},
  journal = {Science},
  volume = {373},
  number = {6560},
  pages = {1235--1239},
  year = {2021},
  doi = {10.1126/science.abf5174}
}

@article{Wang2021PhononNN,
  author = {Wang, Yao and Chen, Zhuoyu and Shi, Tao and Moritz, Brian and Shen, Zhi-Xun and Devereaux, Thomas P.},
  title = {Phonon-Mediated Long-Range Attractive Interaction in One-Dimensional Cuprates},
  journal = {Physical Review Letters},
  volume = {127},
  pages = {197003},
  year = {2021},
  doi = {10.1103/PhysRevLett.127.197003}
}

@article{Jiang2022Enhancing,
  author = {Jiang, Mi},
  title = {Enhancing {$d$}-Wave Superconductivity with Nearest-Neighbor Attraction in the Extended {Hubbard} Model},
  journal = {Physical Review B},
  volume = {105},
  pages = {024510},
  year = {2022},
  doi = {10.1103/PhysRevB.105.024510}
}

@article{Peng2023Enhanced,
  author = {Peng, Cheng and Wang, Yao and Wen, Jiajia and Lee, Young S. and Devereaux, Thomas P. and Jiang, Hong-Chen},
  title = {Enhanced Superconductivity by Near-Neighbor Attraction in the Doped Extended {Hubbard} Model},
  journal = {Physical Review B},
  volume = {107},
  pages = {L201102},
  year = {2023},
  doi = {10.1103/PhysRevB.107.L201102}
}

@article{Qu2022TripletNN,
  author = {Qu, Dai-Wei and Chen, Bin-Bin and Jiang, Hong-Chen and Wang, Yao and Li, Wei},
  title = {Spin-Triplet Pairing Induced by Near-Neighbor Attraction in the Extended {Hubbard} Model for cuprate chain},
  journal = {Communications Physics},
  volume = {5},
  pages = {257},
  year = {2022},
  doi = {10.1038/s42005-022-01030-x}
}

@article{Cao2025DominantP,
  author = {Cao, Zhangkai and Li, Jianyu and Su, Jiahao and Ying, Tao and Tang, Ho-Kin},
  title = {Dominant {$p$}-Wave Pairing Induced by Nearest-Neighbor Attraction in the Square-Lattice Extended {Hubbard} Model},
  journal = {Physical Review B},
  volume = {111},
  pages = {024509},
  year = {2025},
  doi = {10.1103/PhysRevB.111.024509}
}

@article{Zhang2024FiniteMomentum,
  author = {Zhang, Song-Bo and Hu, Lun-Hui and Neupert, Titus},
  title = {Finite-Momentum {Cooper} Pairing in Proximitized Altermagnets},
  journal = {Nature Communications},
  volume = {15},
  pages = {1801},
  year = {2024},
  doi = {10.1038/s41467-024-45951-3}
}

@article{Chakraborty2024,
  author = {Chakraborty, Debmalya and Black-Schaffer, Annica M.},
  title = {Zero-Field Finite-Momentum and Field-Induced Superconductivity in Altermagnets},
  journal = {Physical Review B},
  volume = {110},
  pages = {L060508},
  year = {2024},
  doi = {10.1103/PhysRevB.110.L060508}
}

@misc{Wang2026PlaquettePDW,
  author        = {Wang, Hao-Xin and Yue, Zheng-Yuan
                   and Liu, Wen-Yuan and Gu, Zheng-Cheng},
  title         = {Particle-hole asymmetry and a fluctuating
                   pair-density-wave state in a lightly doped
                   {Mott} insulator on the square lattice},
  year          = {2026},
  eprint        = {2611.14101},
  archivePrefix = {arXiv},
  primaryClass  = {cond-mat.str-el},
  doi           = {10.48550/arXiv.2611.14101},
  note          = {arXiv:2611.14101}
}

@misc{Chen2026AltermagneticMottPDW,
  author = {Chen, Shuai A. and Chen, Qianqian and Yu, Guangyu and Zhu, Zheng},
  title = {Pair-Density Wave from Doping an Altermagnetic {Mott} Insulator},
  year = {2026},
  doi = {10.48550/arXiv.2607.23654},
  eprint = {2607.23654},
  archivePrefix = {arXiv},
  primaryClass = {cond-mat.str-el},
  note = {arXiv:2607.23654}
}

@article{Hong2025AltermagneticPwave,
  author = {Hong, SeungBeom and Park, Moon Jip and Kim, Kyoung-Min},
  title = {Unconventional {$p$}-Wave and Finite-Momentum Superconductivity Induced by Altermagnetism through the Formation of {Bogoliubov} {Fermi} Surface},
  journal = {Physical Review B},
  volume = {111},
  number = {5},
  pages = {054501},
  year = {2025},
  doi = {10.1103/PhysRevB.111.054501}
}

@misc{Liu2026AltermagneticDoping,
  author = {Liu, Ji and Li, Jianyu and Zhang, Peng and Yang, Xiaosen and Tang, Ho-Kin},
  title = {Altermagnetic-doping interplay as a route to enhanced {$d$}-wave pairing in the {Hubbard} model},
  year = {2026},
  doi = {10.48550/arXiv.2603.29377},
  eprint = {2603.29377},
  archivePrefix = {arXiv},
  primaryClass = {cond-mat.supr-con},
  note = {arXiv:2603.29377}
}

@article{Hu2026PairingInstability,
  author = {Hu, Hui and Liu, Zhao and Wang, Jia and Liu, Xia-Ji and Ohashi, Yoji},
  title = {Finite-momentum superconductivity with singlet-triplet mixing in an altermagnetic metal: A pairing instability analysis},
  journal = {Physical Review B},
  volume = {114},
  pages = {214509},
  year = {2026},
  doi = {10.1103/f3fm-bgzz}
}

@misc{Tan2026OrientedTriplet,
  author = {Tan, Shuning and Liu, Ji and Zeng, Minghuan and Ying, Tao and Cao, Zhangkai and Tang, Ho-Kin},
  title = {Oriented Triplet {$p$}-Wave Pairing from {Fermi} surface Anisotropy and Nonlocal Attraction},
  year = {2026},
  doi = {10.48550/arXiv.2601.11267},
  eprint = {2601.11267},
  archivePrefix = {arXiv},
  primaryClass = {cond-mat.supr-con},
  note = {arXiv:2601.11267}
}

@article{Yuan2026DirectionSelective,
  author = {Yuan, Lie and Huang, Junkang and Li, Yu-Xuan and Zhou, Tao},
  title = {Direction-selective triplet pairing and spin-edge locking in altermagnetic metals},
  journal = {Physical Review B},
  volume = {114},
  pages = {204502},
  year = {2026},
  doi = {10.1103/mymv-mgbh}
}

@article{Feiguin2009Anisotropic,
  author = {Feiguin, Adrian E. and Fisher, Matthew P. A.},
  title = {Exotic Paired States with Anisotropic Spin-Dependent {Fermi} Surfaces},
  journal = {Physical Review Letters},
  volume = {103},
  pages = {025303},
  year = {2009},
  doi = {10.1103/PhysRevLett.103.025303}
}

@article{Jotzu2015StateDependent,
  author = {Jotzu, Gregor and Messer, Michael and G{\"o}rg, Frederik and Greif, Daniel and Desbuquois, R{\'e}mi and Esslinger, Tilman},
  title = {Creating State-Dependent Lattices for Ultracold Fermions by Magnetic Gradient Modulation},
  journal = {Physical Review Letters},
  volume = {115},
  pages = {073002},
  year = {2015},
  doi = {10.1103/PhysRevLett.115.073002}
}

@article{Mazurenko2017FermiHubbard,
  author = {Mazurenko, Anton and Chiu, Christie S. and Ji, Geoffrey and Parsons, Maxwell F. and Kan{\'a}sz-Nagy, M{\'a}rton and Schmidt, Richard and Grusdt, Fabian and Demler, Eugene and Greif, Daniel and Greiner, Markus},
  title = {A cold-atom {Fermi--Hubbard} antiferromagnet},
  journal = {Nature},
  volume = {545},
  pages = {462--466},
  year = {2017},
  doi = {10.1038/nature22362}
}

@article{GuardadoSanchez2021Nonlocal,
  author = {Guardado-Sanchez, Elmer and Spar, Benjamin M. and Schauss, Peter and Belyansky, Ron and Young, Jeremy T. and Bienias, Przemyslaw and Gorshkov, Alexey V. and Iadecola, Thomas and Bakr, Waseem S.},
  title = {Quench Dynamics of a {Fermi} Gas with Strong Nonlocal Interactions},
  journal = {Physical Review X},
  volume = {11},
  pages = {021036},
  year = {2021},
  doi = {10.1103/PhysRevX.11.021036}
}

@article{Jiang2025MetallicAltermagnet,
  author = {Jiang, B. and Hu, M. and Bai, J. and Song, Z. and Mu, C. and Qu, G. and Li, W. and Zhu, W. and Pi, H. and Wei, Z. and Sun, Y.-J. and Huang, Y. and Zheng, X. and Peng, Y. and He, L. and Li, S. and Luo, J. and Li, Z. and Chen, G. and Li, H. and Weng, H. and Qian, T.},
  title = {A metallic room-temperature {$d$}-wave altermagnet},
  journal = {Nature Physics},
  volume = {21},
  pages = {754--759},
  year = {2025},
  doi = {10.1038/s41567-025-02822-y}
}

@article{Zhu2026AMProximity,
  author = {Zhu, Ziye and Huang, Richang and Chen, Xianzhang and Cui, Zhou and Duan, Xunkai and Zhang, Jiayong and {\v{Z}}uti{\'c}, Igor and Zhou, Tong},
  title = {Altermagnetic Proximity Effect},
  journal = {Physical Review Letters},
  volume = {136},
  pages = {186702},
  year = {2026},
  doi = {10.1103/kqy8-myz1}
}

@article{Li2026AltermagneticProximity,
  author = {Li, Z. and He, W. and Bai, H. and Wang, Y. and Grutter, A. J. and Shi, G. and Zhang, X. and Kinane, C. and Caruana, A. and Tan, H. R. and Pu, Y. and Zhang, C. and Wang, Y. and Park, H. and Soumyanarayanan, A. and Shen, L. and Yang, H.},
  title = {Electrical manipulation and detection of perpendicular altermagnetic order via a proximitized {Dirac} semimetal},
  journal = {Nature Materials},
  year = {2026},
  doi = {10.1038/s41563-026-02721-4}
}

@article{Chakhalian2007Orbital,
  author  = {Chakhalian, J. and Freeland, J. W. and Habermeier, H.-U.
             and Cristiani, G. and Khaliullin, G. and van Veenendaal, M.
             and Keimer, B.},
  title   = {Orbital Reconstruction and Covalent Bonding at an Oxide Interface},
  journal = {Science},
  volume  = {318},
  number  = {5853},
  pages   = {1114--1117},
  year    = {2007},
  doi     = {10.1126/science.1149338}
}

@article{Sarkar2024Composite,
  author = {Sarkar, S. and Capu, R. and Pashkevich, Y. G. and Knobel, J. and Cantarino, M. R. and Nag, A. and Kummer, K. and Betto, D. and Sant, R. and Nicholson, C. W. and Khmaladze, J. and Zhou, K.-J. and Brookes, N. B. and Monney, C. and Bernhard, C.},
  title = {Composite antiferromagnetic and orbital order with altermagnetic properties at a cuprate/manganite interface},
  journal = {PNAS Nexus},
  volume = {3},
  number = {4},
  pages = {pgae100},
  year = {2024},
  doi = {10.1093/pnasnexus/pgae100}
}

@article{zylh-rqxl,
  author = {Chakraborty, Debmalya and Black-Schaffer, Annica M.},
  title = {Constraints on Superconducting Pairing in Altermagnets},
  journal = {Physical Review B},
  volume = {112},
  number = {1},
  pages = {014516},
  year = {2025},
  doi = {10.1103/zylh-rqxl}
}

@article{Mironov2026Hybrid,
  author = {Mironov, S. V. and Mel'nikov, A. S. and Buzdin, A. I.},
  title = {Perspectives on magnetic/superconductor hybrid systems: Long-range electromagnetic phenomena induced by proximity effect and interfacial spin--orbit coupling},
  journal = {Journal of Applied Physics},
  volume = {140},
  pages = {070901},
  year = {2026},
  doi = {10.1063/5.0336356}
}

@article{Visani2012EqualSpin,
  author = {Visani, C. and Sefrioui, Z. and Tornos, J. and Leon, C. and Briatico, J. and Bibes, M. and Barth{\'e}l{\'e}my, A. and Santamar{\'i}a, J. and Villegas, J. E.},
  title = {Equal-spin {Andreev} reflection and long-range coherent transport in high-temperature superconductor/half-metallic ferromagnet junctions},
  journal = {Nature Physics},
  volume = {8},
  pages = {539--543},
  year = {2012},
  doi = {10.1038/nphys2318}
}

@article{Papaj2023Andreev,
  author  = {Papaj, Micha{\l}},
  title   = {{Andreev} reflection at the altermagnet-superconductor interface},
  journal = {Physical Review B},
  volume  = {108},
  number  = {6},
  pages   = {L060508},
  year    = {2023},
  doi     = {10.1103/PhysRevB.108.L060508}
}

@article{Ouassou2023Josephson,
  author = {Ouassou, Jabir Ali and Brataas, Arne and Linder, Jacob},
  title = {{dc} {Josephson} Effect in Altermagnets},
  journal = {Physical Review Letters},
  volume = {131},
  pages = {076003},
  year = {2023},
  doi = {10.1103/PhysRevLett.131.076003}
}

@article{Cheng2024OrientationJosephson,
  author = {Cheng, Qiang and Sun, Qing-Feng},
  title = {Orientation-Dependent {Josephson} Effect in Spin-Singlet Superconductor/Altermagnet/Spin-Triplet Superconductor Junctions},
  journal = {Physical Review B},
  volume = {109},
  pages = {024517},
  year = {2024},
  doi = {10.1103/PhysRevB.109.024517}
}

@article{Zhao2025Orientation,
  author = {Zhao, W. and Fukaya, Y. and Burset, P. and Cayao, J. and Tanaka, Y. and Lu, B.},
  title = {Orientation-dependent transport in junctions formed by {$d$}-wave altermagnets and {$d$}-wave superconductors},
  journal = {Physical Review B},
  volume = {111},
  pages = {184515},
  year = {2025},
  doi = {10.1103/PhysRevB.111.184515}
}

@article{Zhang1995ConstrainedPath,
  author = {Zhang, Shiwei and Carlson, Joe and Gubernatis, James E.},
  title = {Constrained Path Quantum {Monte Carlo} Method for Fermion Ground States},
  journal = {Physical Review Letters},
  volume = {74},
  pages = {3652--3655},
  year = {1995},
  doi = {10.1103/PhysRevLett.74.3652}
}

@article{Zhang1997ConstrainedPath,
  author = {Zhang, Shiwei and Carlson, Joe and Gubernatis, James E.},
  title = {Constrained Path {Monte Carlo} Method for Fermion Ground States},
  journal = {Physical Review B},
  volume = {55},
  number = {12},
  pages = {7464--7477},
  year = {1997},
  doi = {10.1103/PhysRevB.55.7464}
}

@article{Nguyen2014CPMC,
  author  = {Nguyen, Huy and Shi, Hao and Xu, Jie and Zhang, Shiwei},
  title   = {{CPMC-Lab}: A {Matlab} package for {Constrained Path Monte Carlo}
             calculations},
  journal = {Computer Physics Communications},
  volume  = {185},
  number  = {12},
  pages   = {3344--3357},
  year    = {2014},
  doi     = {10.1016/j.cpc.2014.08.003}
}

@article{Trotter1959Product,
  author  = {Trotter, H. F.},
  title   = {On the product of semi-groups of operators},
  journal = {Proceedings of the American Mathematical Society},
  volume  = {10},
  number  = {4},
  pages   = {545--551},
  year    = {1959},
  doi     = {10.1090/S0002-9939-1959-0108732-6}
}

@article{Suzuki1976Generalized,
  author  = {Suzuki, Masuo},
  title   = {Generalized {Trotter}'s formula and systematic approximants
             of exponential operators and inner derivations with
             applications to many-body problems},
  journal = {Communications in Mathematical Physics},
  volume  = {51},
  number  = {2},
  pages   = {183--190},
  year    = {1976},
  doi     = {10.1007/BF01609348}
}

@article{Hubbard1959Calculation,
  author  = {Hubbard, J.},
  title   = {Calculation of Partition Functions},
  journal = {Physical Review Letters},
  volume  = {3},
  number  = {2},
  pages   = {77--78},
  year    = {1959},
  doi     = {10.1103/PhysRevLett.3.77}
}

@article{LeBlanc2015Benchmark,
  author  = {LeBlanc, J. P. F. and Antipov, Andrey E. and Becca, Federico
             and Bulik, Ireneusz W. and Chan, Garnet Kin-Lic and Chung, Chia-Min
             and Deng, Youjin and Ferrero, Michel and Henderson, Thomas M.
             and Jim{\'e}nez-Hoyos, Carlos A. and Kozik, E. and Liu, Xuan-Wen
             and Millis, Andrew J. and Prokof'ev, N. V. and Qin, Mingpu
             and Scuseria, Gustavo E. and Shi, Hao and Svistunov, B. V.
             and Tocchio, Luca F. and Tupitsyn, I. S. and White, Steven R.
             and Zhang, Shiwei and Zheng, Bo-Xiao and Zhu, Zhenyue and Gull, Emanuel},
  collaboration = {Simons Collaboration on the Many-Electron Problem},
  title   = {Solutions of the Two-Dimensional {Hubbard} Model: {Benchmarks}
             and Results from a Wide Range of Numerical Algorithms},
  journal = {Physical Review X},
  volume  = {5},
  number  = {4},
  pages   = {041041},
  year    = {2015},
  doi     = {10.1103/PhysRevX.5.041041}
}

@article{Cao2024ExoticBoseMetal,
  author = {Cao, Zhangkai and Su, Jiahao and Li, Jianyu and Ying, Tao and Wang, Wansheng and Sun, Jin-Hua and Tang, Ho-Kin and Lin, Hai-Qing},
  title = {Exotic {$d$}-wave {Cooper} pair {Bose} metal in two dimensions},
  journal = {Physical Review B},
  volume = {110},
  number = {22},
  pages = {224522},
  year = {2024},
  doi = {10.1103/PhysRevB.110.224522}
}

@article{Wang2026AtomicScale,
  author = {Wang, Zhuying and Yu, Shuikang and Cheng, Xingkai
            and Xiao, Xiaoyu and Ma, Wanru and Ma, Yitian
            and Quan, Feixiong and Song, Hongxi
            and Zhang, Kunming and Zhang, Yunmei
            and Liu, Wenhao and Yadav, Priti
            and Sheng, Haohao and Wang, Aifeng
            and Shi, Xiangbiao and Wang, Zhijun
            and Niu, Qian and Gao, Yang and Xiang, Bin
            and Liu, Junwei and Wang, Zhenyu
            and Chen, Xianhui},
  title = {Atomic-Scale Spin Sensing of a {2D} {$d$}-Wave
           Altermagnet via Helical Tunnelling},
  journal = {Nature},
  volume = {660},
  number = {8145},
  pages = {695--702},
  year = {2026},
  doi = {10.1038/s41586-026-11257-1}
}

\clearpage
\begin{appendices}

\makeatletter
\setlength{\@fptop}{0pt}
\setlength{\@fpsep}{8pt}
\setlength{\@fpbot}{0pt plus 1fil}
\makeatother

\setcounter{figure}{0}
\renewcommand{\figurename}{Fig.}
\renewcommand{\thefigure}{S\arabic{figure}}
\providecommand{\theHfigure}{}
\renewcommand{\theHfigure}{supp.\arabic{figure}}

\begin{figure}[!t]
    \centering
    \includegraphics[width=\linewidth]{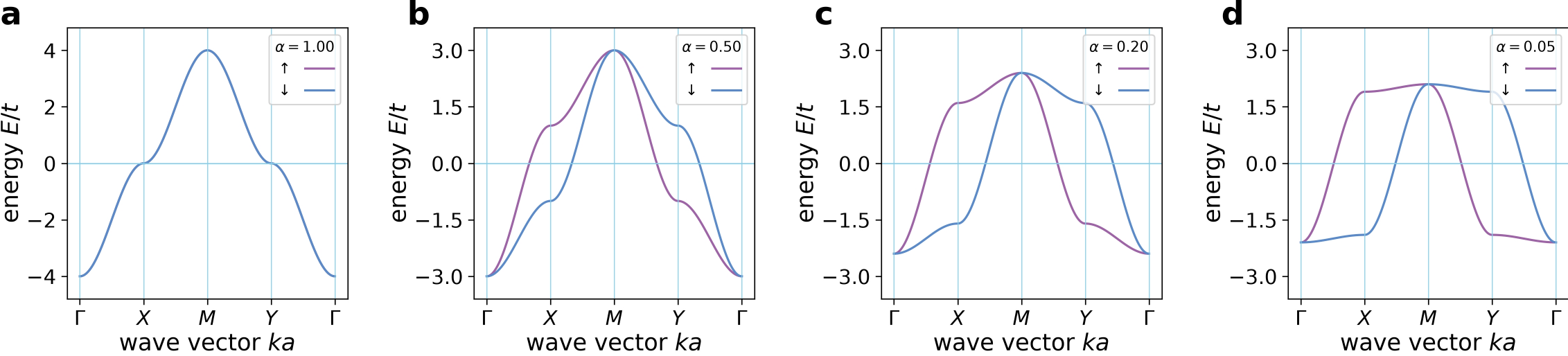}
    \caption{%
\textbf{Noninteracting spin-resolved band dispersions.}
Spin-resolved band dispersions along the high-symmetry path
$\Gamma$--$X$--$M$--$Y$--$\Gamma$ for
\textbf{a}, $\alpha=1.00$;
\textbf{b}, $\alpha=0.50$;
\textbf{c}, $\alpha=0.20$; and
\textbf{d}, $\alpha=0.05$.
Magenta and blue curves denote the spin-up and spin-down branches,
respectively. The bands are degenerate in the spin-isotropic limit
$\alpha=1$ and become progressively spin split as the hopping anisotropy
is increased. Energies are expressed in units of $t$.
    }
    \label{fig:supp_band_dispersion}
\end{figure}

\clearpage

\begin{figure}[!t]
    \centering
    \includegraphics[width=\linewidth]{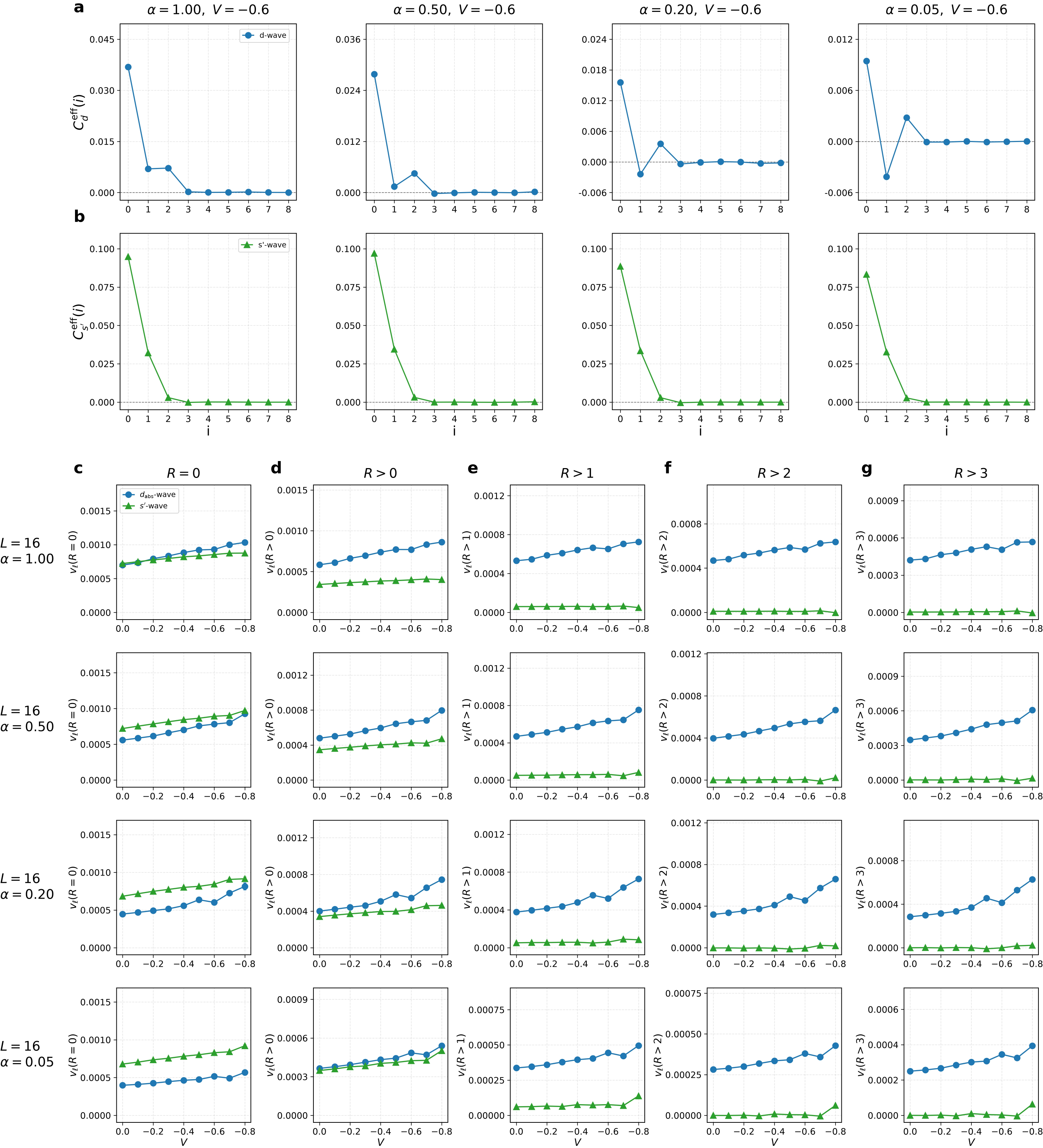}
    \caption{%
\textbf{Real-space and distance-filtered singlet pairing diagnostics.}
Results are obtained on a $16\times16$ lattice at $U=3$ and $n\simeq0.85$.
\textbf{a,b}, Connected \(d\)-wave and extended-\(s\)-wave
real-space correlations, respectively, at \(V=-0.6\).
Within each row, the four panels correspond from left to right to
\(\alpha=1.00,0.50,0.20,0.05\). The index \(i\) labels the
separation between the pair-operator anchor sites.
\textbf{c--g}, Distance-filtered diagnostics versus \(V\), with
columns corresponding to the plotted selections \(R=0\), \(R>0\),
\(R>1\), \(R>2\), and \(R>3\), respectively. Rows correspond
to \(\alpha=1.00,0.50,0.20,0.05\), from top to bottom.
Blue and green curves represent the \(d\) and \(s'\) channels.
The \(d\)-wave diagnostic in \textbf{c--g} uses absolute-valued
correlations, whereas the \(s'\) diagnostic retains their signs;
these quantities cannot be directly ranked as coherent pairing
strengths. Excluding the shortest separations strongly reduces
the displayed \(s'\) contribution. These finite-size diagnostics are intended to characterize the spatial distribution of the connected correlations; they do not by themselves establish or exclude long-range order in either channel. Error bars denote CPQMC statistical
uncertainties.
    }
    \label{fig:supp_singlet_distance_filter}
\end{figure}

\clearpage

\begin{figure}[!t]
    \centering
    \includegraphics[width=\linewidth]{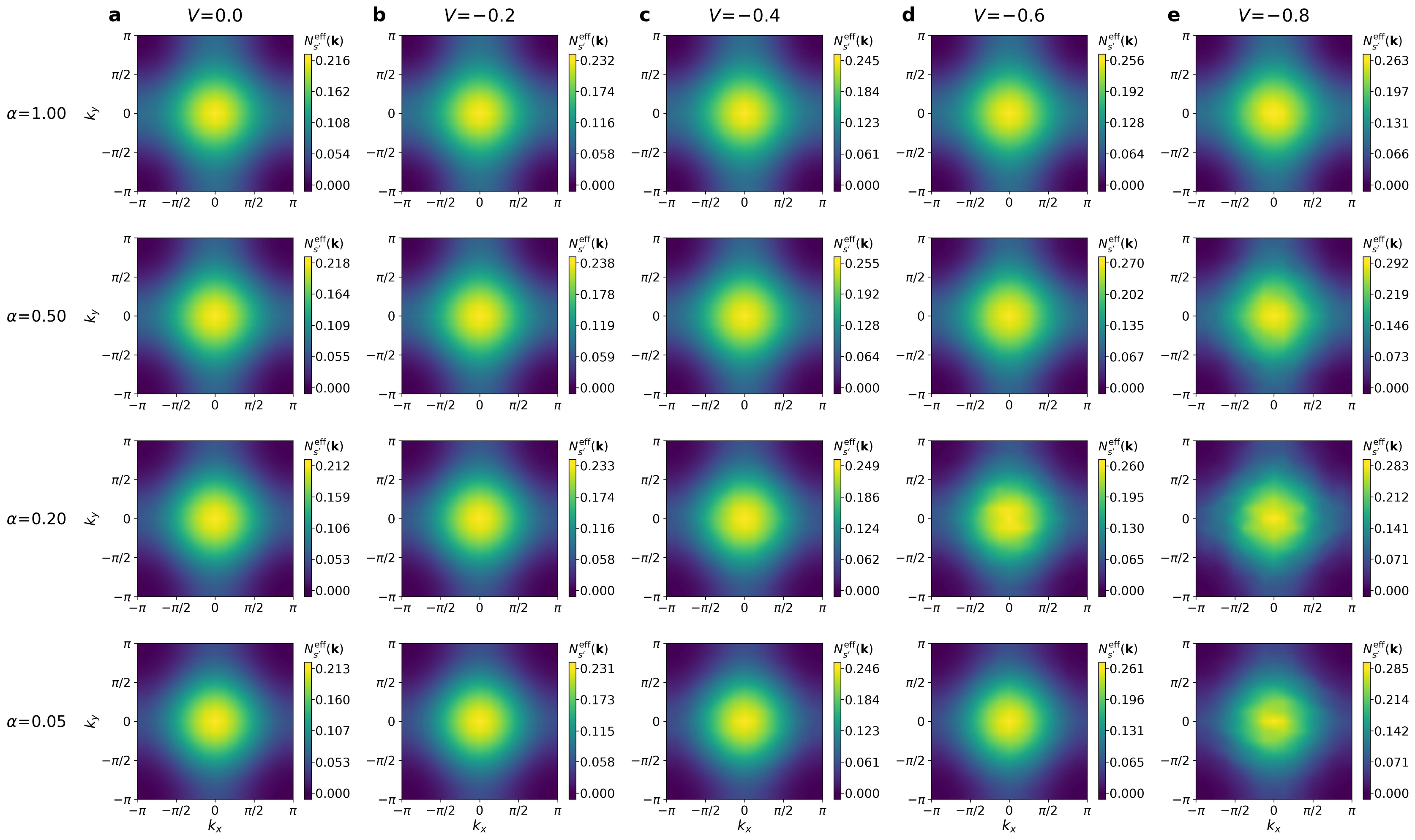}
    \caption{%
\textbf{Momentum-resolved extended-$s$-wave pairing vertex.}
The connected vertex $N^{\rm eff}_{s'}(\bm{k})$ is calculated on a
$16\times16$ lattice at $n\simeq0.85$.
Columns \textbf{a--e} correspond to
$V=0,-0.2,-0.4,-0.6,-0.8$, respectively.
Rows correspond to $\alpha=1.00,0.50,0.20,0.05$, from top to bottom.
Here $\bm{k}$ denotes the pair center-of-mass momentum.
The response exhibits a broad maximum around $\Gamma=(0,0)$
throughout the displayed parameter range, with the peak magnitude
increasing with $|V|$ at each fixed $\alpha$.
This broad momentum-space structure is consistent with the substantial
short-distance contributions examined in Supplementary
Fig.~\ref{fig:supp_singlet_distance_filter}; the peak magnitude alone, however, does not
establish long-range pair coherence.
Each momentum map has its own color scale.
    }
    \label{fig:supp_extended_s_momentum}
\end{figure}

\clearpage

\begin{figure}[!t]
    \centering
    \includegraphics[width=\linewidth]{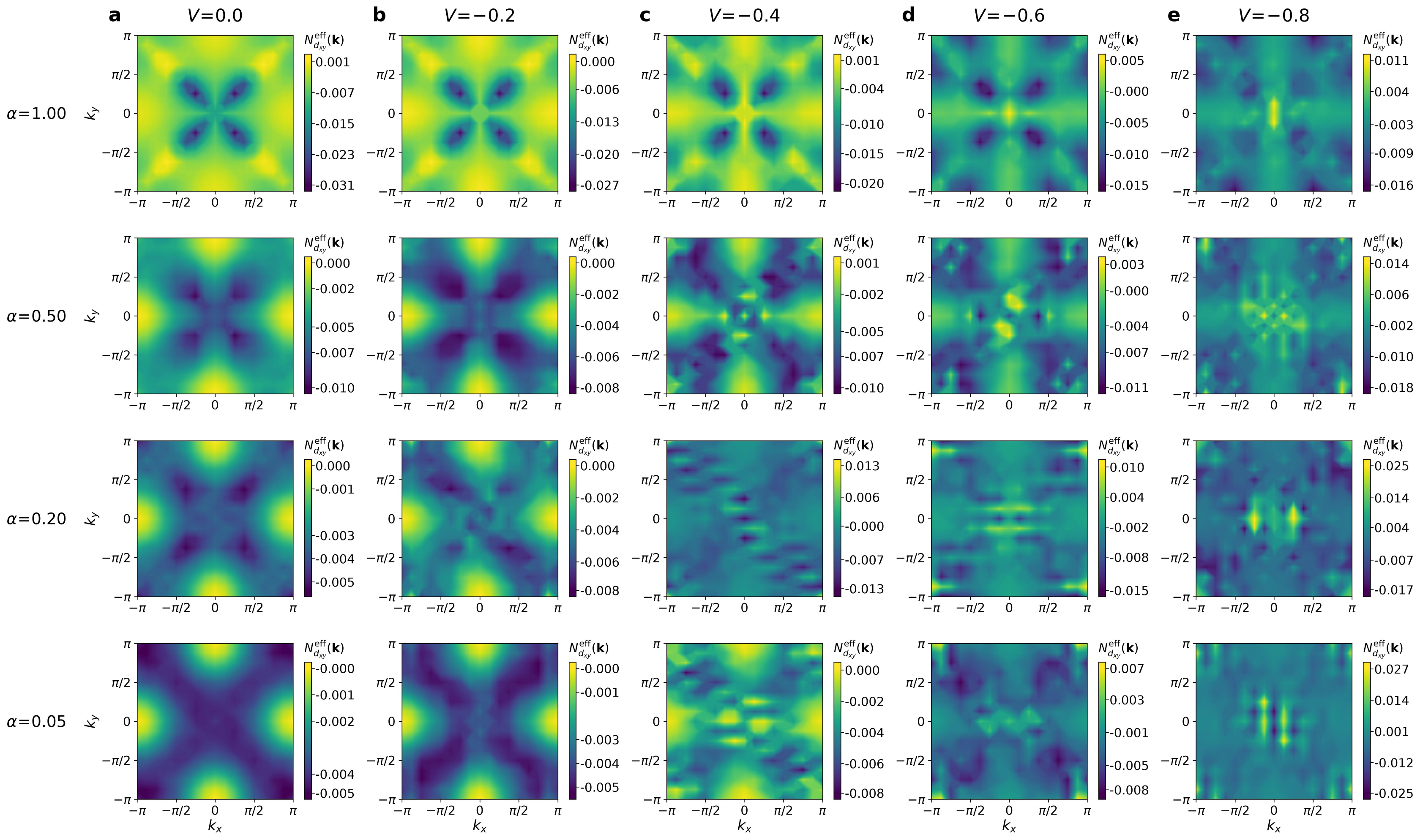}
    \caption{%
\textbf{Momentum-resolved $d_{xy}$-wave pairing vertex.}
The connected vertex $N^{\rm eff}_{d_{xy}}(\bm{k})$ is calculated
on a $16\times16$ lattice at $n\simeq0.85$.
Columns \textbf{a--e} correspond to
\(V=0,-0.2,-0.4,-0.6,-0.8\), respectively.
Rows correspond to \(\alpha=1.00,0.50,0.20,0.05\), from top to bottom.
The \(d_{xy}\) response remains subleading relative to the
dominant \(d\)- and \(p\)-wave responses discussed in the
main text. Each map has its own color scale.
Negative values indicate that the full pair structure
factor lies below the corresponding normal Wick contribution.
    }
    \label{fig:supp_dxy_momentum}
\end{figure}

\clearpage

\begin{figure}[!t]
    \centering
    \includegraphics[width=\linewidth]{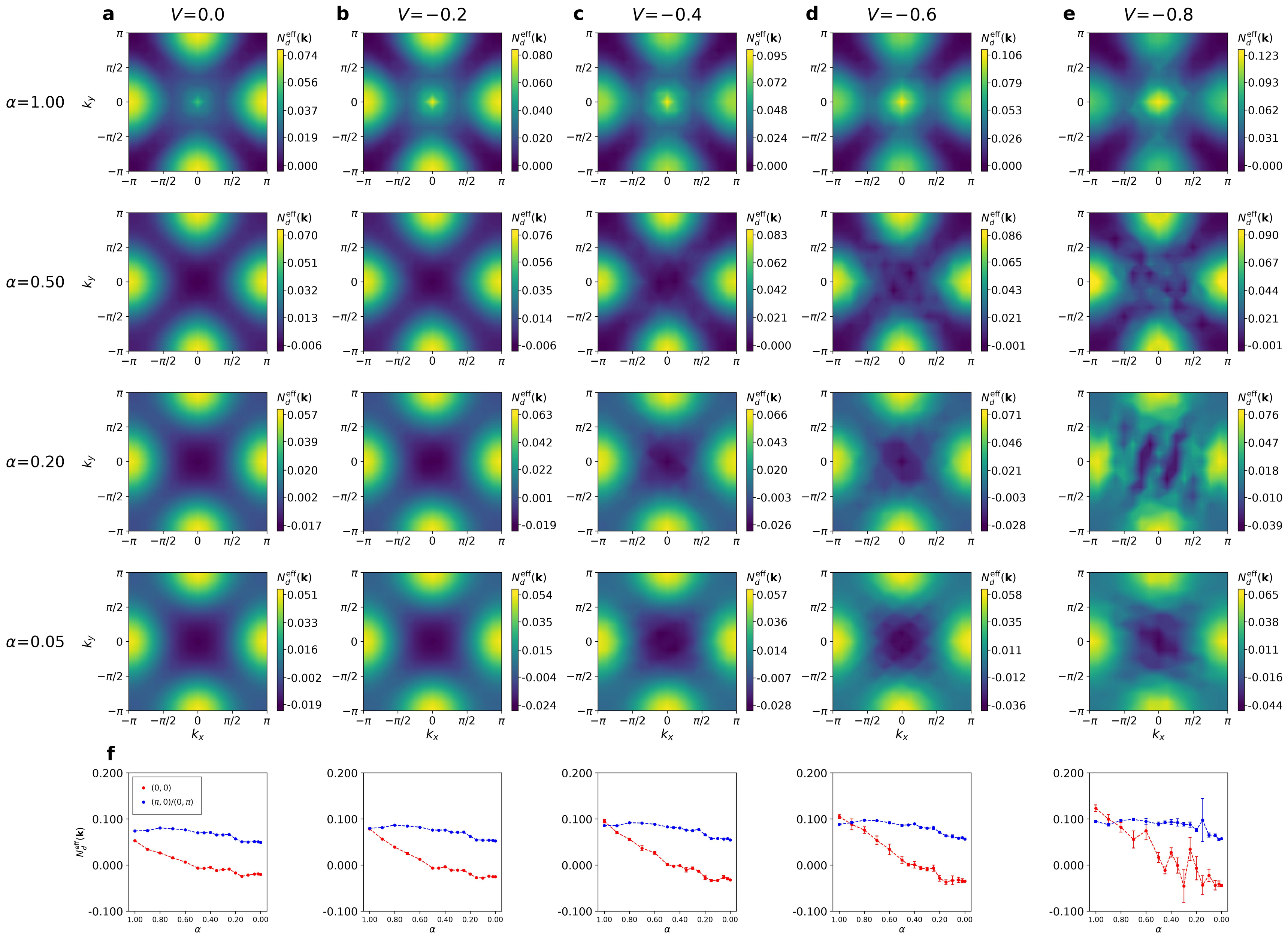}
    \caption{%
\textbf{Momentum-space evolution of the connected $d$-wave pairing vertex.}
Results are obtained on a $16\times16$ lattice at $n\simeq0.85$.
Columns \textbf{a--e} show $N^{\rm eff}_{d}(\bm{k})$ for
$V=0.0,-0.2,-0.4,-0.6,-0.8$, respectively.
Rows correspond to $\alpha=1.00,0.50,0.20,0.05$, from top to bottom.
Here $\bm{k}$ denotes the pair center-of-mass momentum.
\textbf{f}, Uniform $\Gamma=(0,0)$ (red) and finite-momentum
$X=(\pi,0)$/$Y=(0,\pi)$ (blue) components plotted as functions of
$\alpha$. The five panels correspond, from left to right, to the
same fixed values of $V$ as columns \textbf{a--e}.
The $X/Y$-centered response is already present at $V=0$ in the
spin-isotropic limit. Increasing $|V|$ at $\alpha=1$ enhances
the uniform component more rapidly than the $X/Y$-centered component.
Decreasing $\alpha$, in contrast, suppresses the uniform response
more strongly, increasing the relative prominence of the
pre-existing finite-momentum component.
Error bars in \textbf{f} denote CPQMC statistical uncertainties.
Each momentum map has its own color scale.
    }
    \label{fig:supp_d_connected_momentum}
\end{figure}

\clearpage

\begin{figure}[!t]
    \centering
    \includegraphics[width=\linewidth]{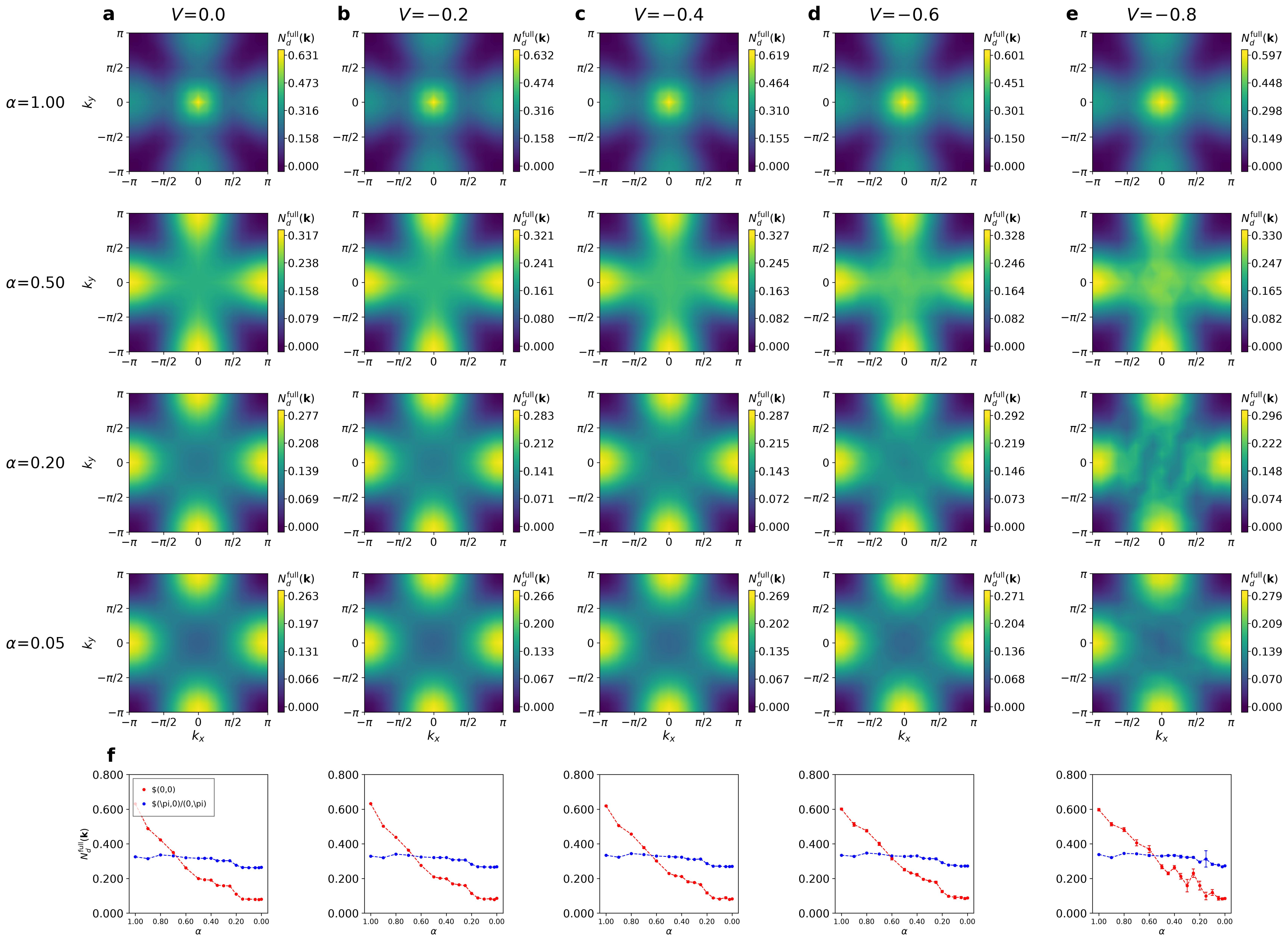}
    \caption{%
Unsubtracted momentum-resolved \(d\)-wave pair correlations on a
\(16\times16\) lattice at \(U=3\) and \(n\simeq0.85\).
Columns \textbf{a--e} of the momentum maps show
\(N_d^{\rm full}(\bm Q)\) for
\(V=0,-0.2,-0.4,-0.6,-0.8\), respectively. The four map rows
correspond to \(\alpha=1.00,0.50,0.20,0.05\), from top to bottom.
\textbf{f}, The five bottom panels compare the full
\(\Gamma\)-centered and \(X/Y\)-centered components versus
\(\alpha\), with \(V\) fixed by the heading of the corresponding
column. The full correlator retains the normal-Wick contribution
and satisfies
\(N_d^{\rm full}=N_d^{\rm bubble}+N_d^{\rm eff}\), with the
same operator normalization as Supplementary Fig.~\ref{fig:supp_d_connected_momentum}.
At \(\alpha=1\), the full response has a larger
\(\Gamma\)-centered peak accompanied by secondary \(X/Y\)
weight. Comparing the \(\alpha=1\) values across the five fixed-\(V\)
panels shows a modest overall decrease of the full uniform
component as \(|V|\) increases, rather than the enhancement seen
in its connected counterpart. The plotted \(\bm k\) in the maps
denotes pair momentum \(\bm Q\). Each map has its own color
scale; error bars in \textbf{f} denote CPQMC statistical uncertainties.
    }
    \label{fig:supp_d_full_momentum}
\end{figure}

\clearpage

\begin{figure}[!t]
    \centering
    \includegraphics[width=0.8\linewidth]{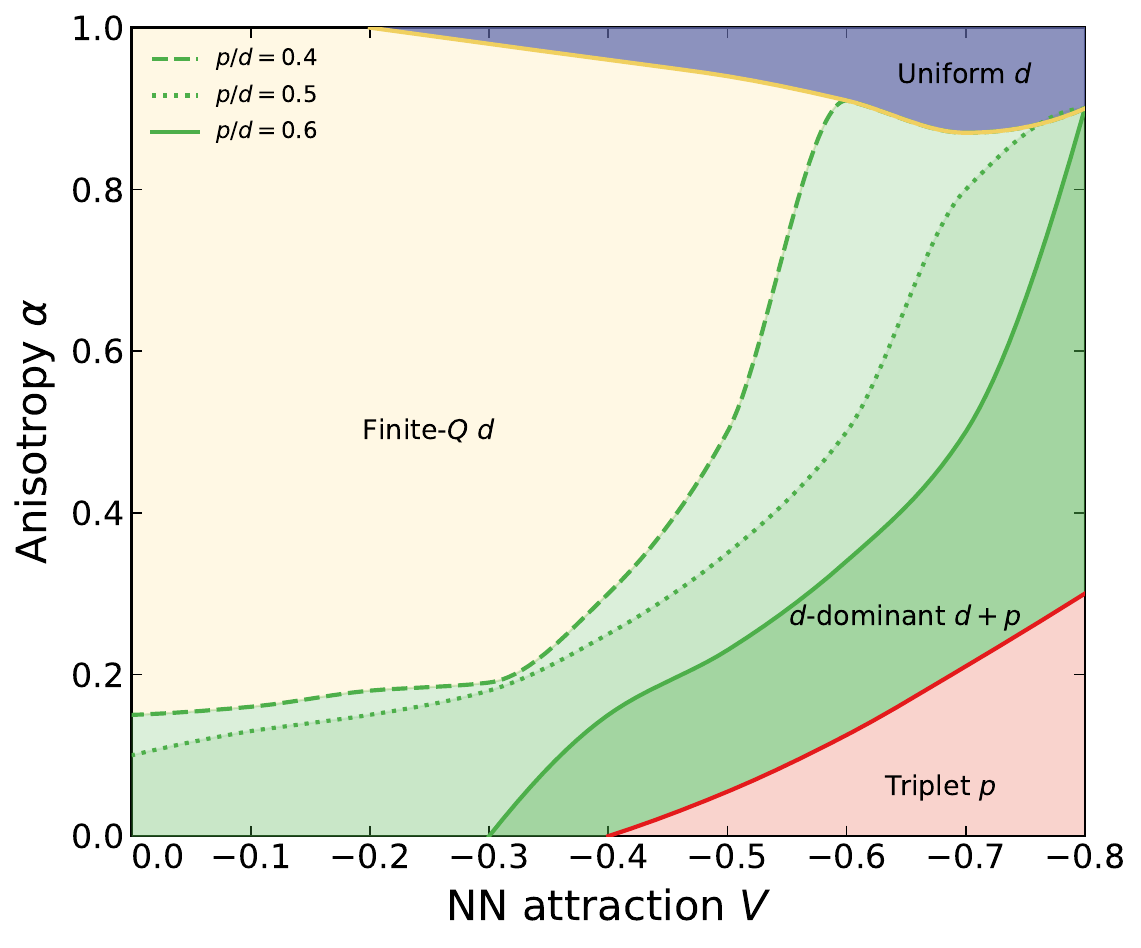}
    \caption{%
\textbf{Dependence of the intermediate pairing regime on the
triplet-to-singlet peak ratio.}
The ratio $R_{p/d}=M_p/M_d$ compares the largest connected peak among
the six triplet $p$-wave components with the connected singlet $d$-wave
peak on the $16\times16$ lattice. The green dashed, dotted, and solid
lines show the boundaries obtained with lower cutoffs of
$R_{p/d}=0.4$, $0.5$, and $0.6$, respectively. The dotted line
corresponds to the cutoff used in Fig.~\ref{fig:phase}b. For each choice, the
$d$-dominant $d+p$ regime extends from the corresponding green line
to the red line at $R_{p/d}=1$, where the two peak weights are equal.
    }
    \label{fig:supp_ratio_cutoff}
\end{figure}

\clearpage

\begin{figure}[!t]
    \centering
    \includegraphics[width=\linewidth]{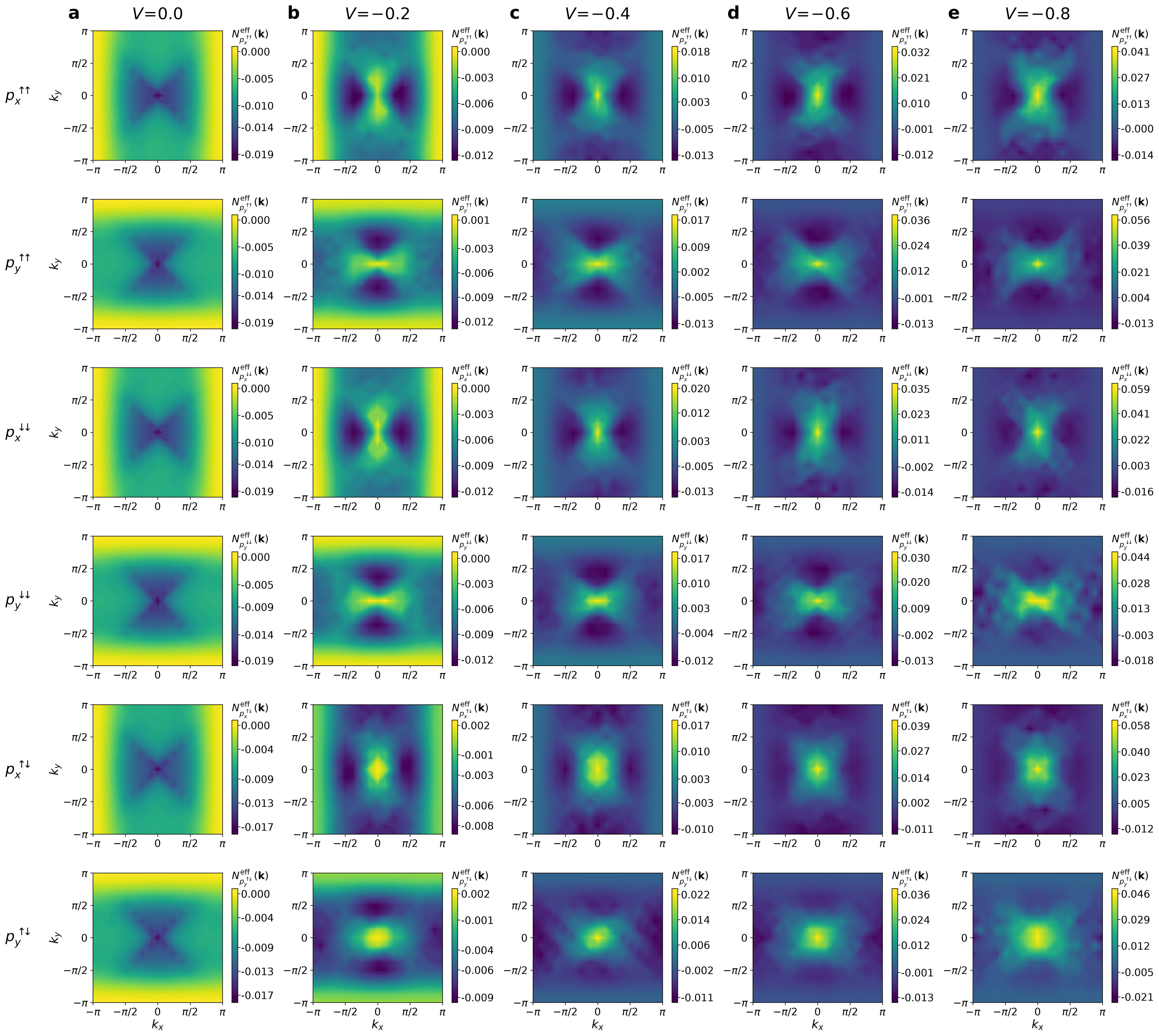}
    \caption{%
\textbf{Momentum-resolved triplet $p$-wave pairing vertices in the spin-isotropic limit.}
Results are shown for $\alpha=1.00$ on a $16\times16$ lattice at $n\simeq0.85$.
Columns \textbf{a--e} correspond to
$V=0,-0.2,-0.4,-0.6,-0.8$, respectively.
From top to bottom, the six rows display
$N^{\rm eff}_{\eta}(\bm{k})$ for
$p_x^{\uparrow\uparrow}$,
$p_y^{\uparrow\uparrow}$,
$p_x^{\downarrow\downarrow}$,
$p_y^{\downarrow\downarrow}$,
$p_x^{\uparrow\downarrow}$, and
$p_y^{\uparrow\downarrow}$.
The opposite-spin components use the symmetric triplet spin combination.
Here $\bm{k}$ denotes the pair center-of-mass momentum.
Finite nearest-neighbor attraction enhances the positive triplet response
throughout this spin-isotropic scan.
The anisotropy dependence of the momentum-resolved triplet correlations
at fixed $V$ is shown in Supplementary Fig.~\ref{fig:supp_triplet_anisotropy}.
Each momentum map has its own color scale.
    }
    \label{fig:supp_triplet_isotropic}
\end{figure}

\clearpage

\begin{figure}[!t]
    \centering
    \includegraphics[width=\linewidth]{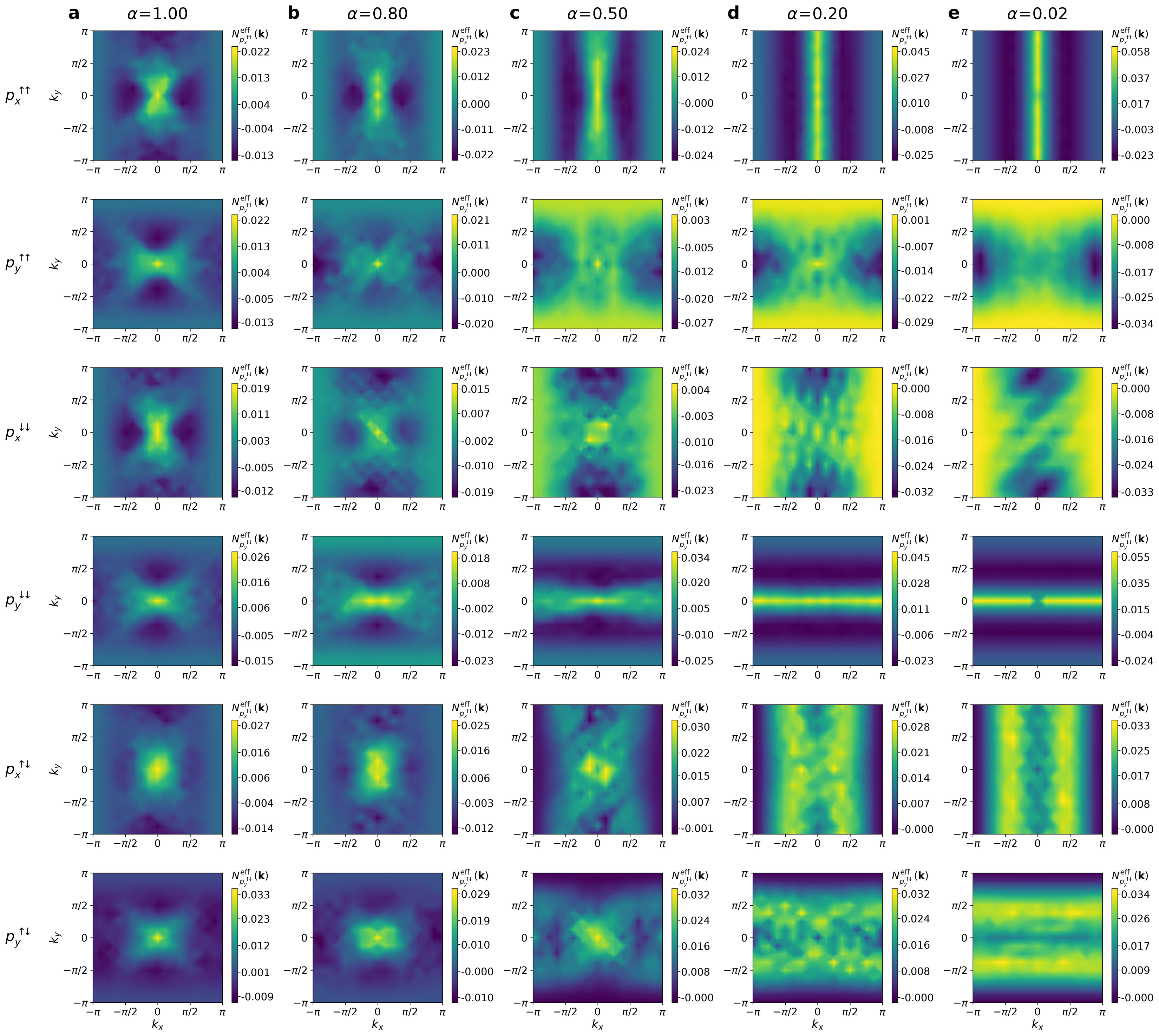}
    \caption{%
\textbf{Anisotropy dependence of momentum-resolved triplet $p$-wave pairing vertices.}
Results are shown at fixed nearest-neighbor attraction $V=-0.50$.
Columns \textbf{a--e} correspond to
$\alpha=1.00,0.80,0.50,0.20,0.02$, respectively.
From top to bottom, the six rows display the connected vertices
$N^{\rm eff}_{\eta}(\bm{k})$ for
$p_x^{\uparrow\uparrow}$,
$p_y^{\uparrow\uparrow}$,
$p_x^{\downarrow\downarrow}$,
$p_y^{\downarrow\downarrow}$,
$p_x^{\uparrow\downarrow}$, and
$p_y^{\uparrow\downarrow}$.
The opposite-spin components use the symmetric triplet spin combination.
Here $\bm{k}$ denotes the pair center-of-mass momentum.
As $\alpha$ decreases, the triplet response develops increasingly
directional momentum-space structures. Strong hopping anisotropy
enhances the $p_x^{\uparrow\uparrow}$ and $p_y^{\downarrow\downarrow}$
responses, whereas the $p_y^{\uparrow\uparrow}$ and
$p_x^{\downarrow\downarrow}$ components remain comparatively weak.
The equal-spin components form two symmetry-related pairs,
$p_x^{\uparrow\uparrow}\leftrightarrow p_y^{\downarrow\downarrow}$
and
$p_y^{\uparrow\uparrow}\leftrightarrow p_x^{\downarrow\downarrow}$,
under a \(90^\circ\) lattice rotation combined with interchange of the spin labels.
The symmetric opposite-spin $p_x$ and $p_y$ responses exhibit
correspondingly rotated momentum-space structures.
Each momentum map has its own color scale.
    }
    \label{fig:supp_triplet_anisotropy}
\end{figure}

\clearpage

\begin{figure}[!t]
    \centering
    \includegraphics[width=0.8\linewidth]{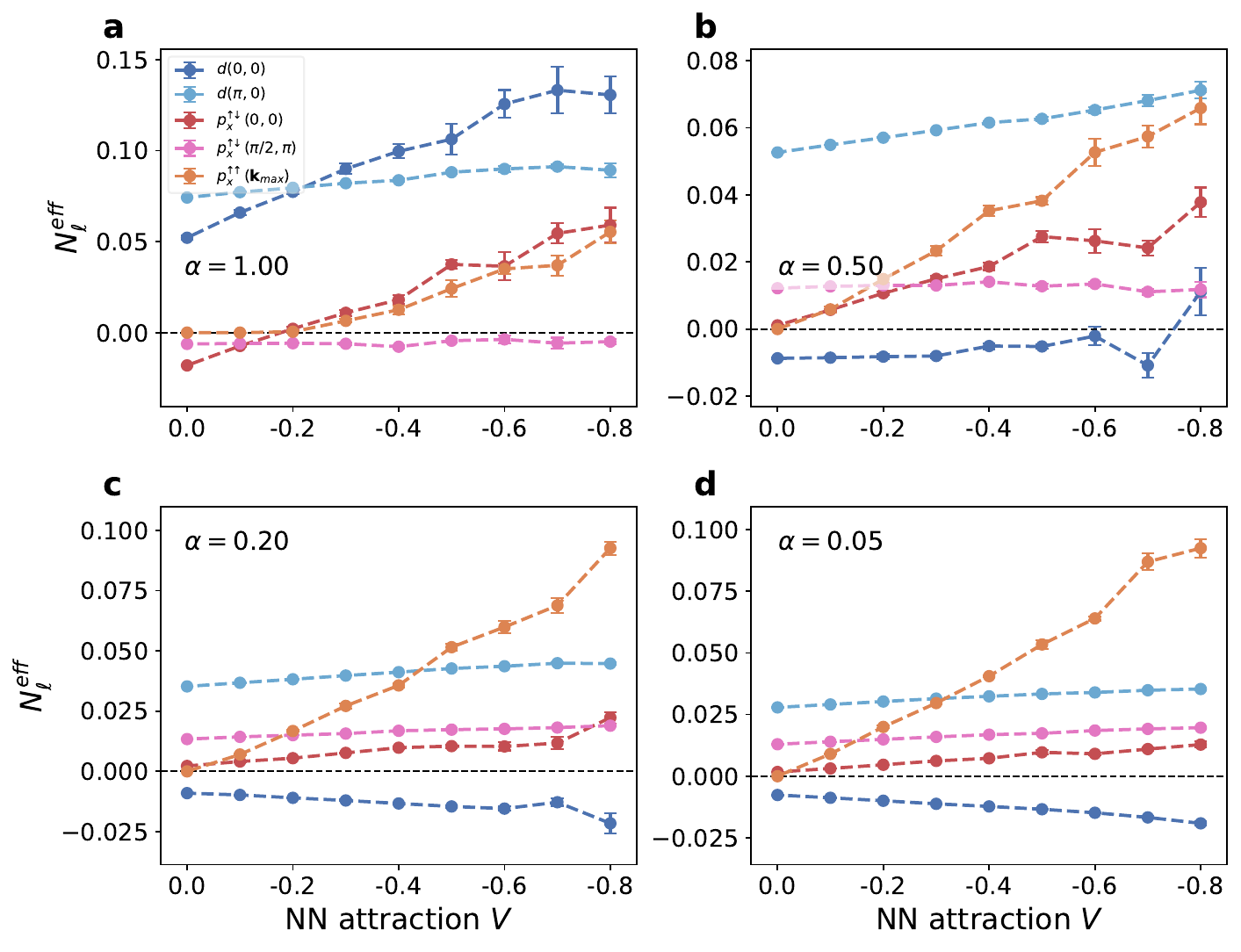}
    \caption{%
\textbf{Component-resolved pairing correlations at fixed bandwidth.}
Panels \textbf{a}--\textbf{d} show the connected pairing correlations
$N_{\ell}^{\mathrm{eff}}$ as a function of the nearest-neighbour interaction
$V$ at $\alpha=1.00$, $0.50$, $0.20$, and $0.05$, respectively, on a
$16\times16$ lattice at filling $n\simeq0.85$. The hopping amplitudes vary with \(\alpha\) at fixed noninteracting bandwidth
\(W=4(t_{x\uparrow}+t_{y\uparrow})\). The five curves and momentum selections
are the same as in Fig.~\ref{fig:evolution}, including the equal-spin
\(p_x^{\uparrow\uparrow}\) peak maximized over pair momentum
(\(\bm k_{\max}\) in the legend).
Error bars denote CPQMC statistical uncertainties.
    }
    \label{fig:supp_fixed_bandwidth}
\end{figure}

\clearpage

\begin{figure}[!t]
    \centering
    \includegraphics[width=0.8\linewidth]{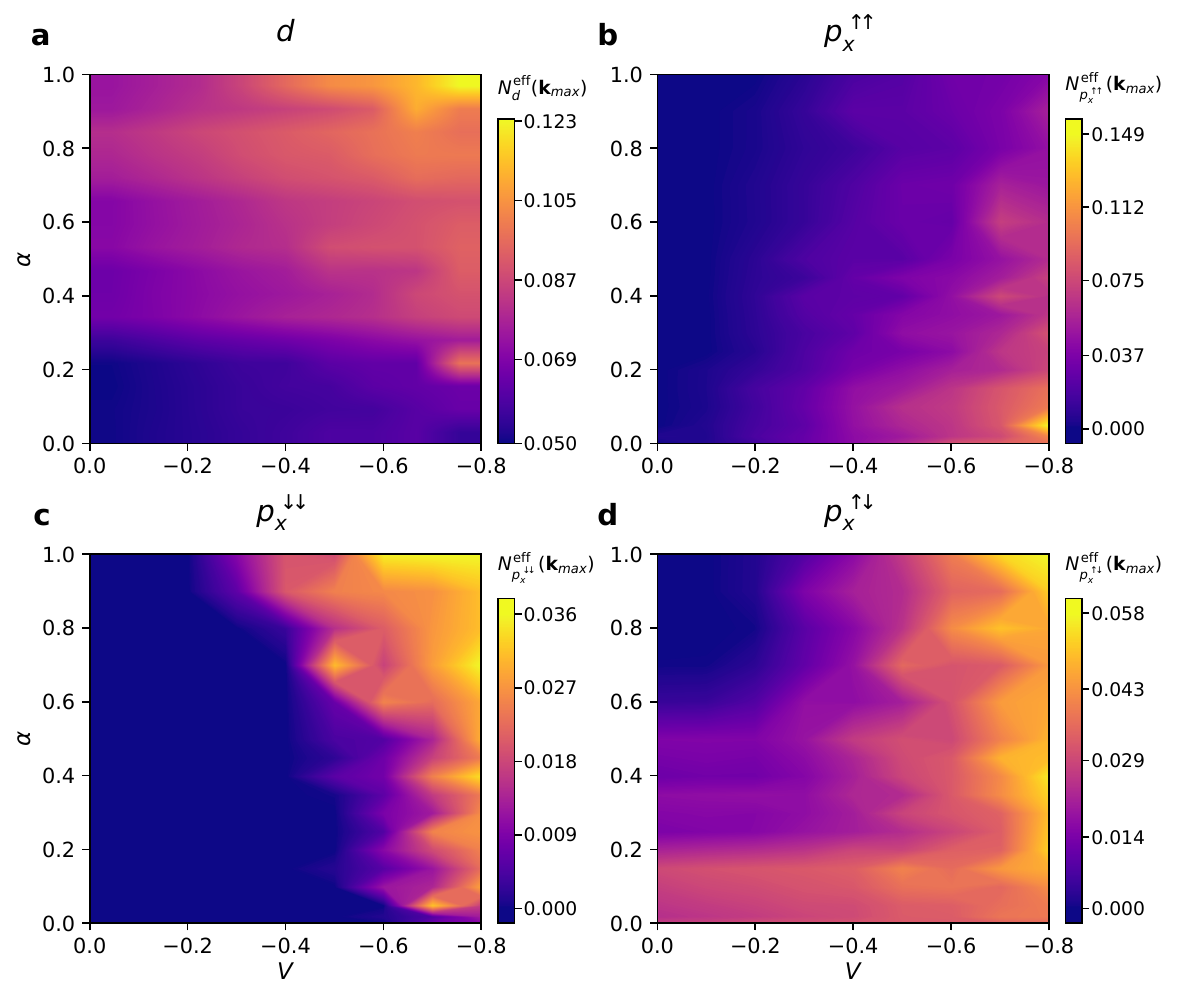}
    \caption{%
\textbf{Peak connected pairing vertices in the $V$--$\alpha$ plane.}
\textbf{a}, $d$-wave response.
\textbf{b}, Equal-spin $p_x^{\uparrow\uparrow}$ response.
\textbf{c}, Equal-spin $p_x^{\downarrow\downarrow}$ response.
\textbf{d}, Symmetric opposite-spin $p_x^{\uparrow\downarrow}$ response.
Each panel displays $N^{\rm eff}_{\eta}(\bm{k}_{\rm max})$,
obtained by maximizing the connected vertex over the pair
center-of-mass momentum independently for each channel and
parameter point.
The $d$-wave response is strongest at weak hopping anisotropy
and large $|V|$, whereas the equal-spin $p_x^{\uparrow\uparrow}$
response is most pronounced at strong anisotropy and sizable
nearest-neighbor attraction.
The $p_x^{\downarrow\downarrow}$ and symmetric opposite-spin
$p_x^{\uparrow\downarrow}$ components exhibit distinct parameter
dependences rather than a uniform enhancement with increasing
anisotropy.
Each panel uses an independent color scale; comparisons between
channels should therefore be based on the numerical values
rather than on color intensity alone.
    }
    \label{fig:supp_pairing_peak_map}
\end{figure}

\clearpage

\begin{figure}[!t]
    \centering
    \includegraphics[width=0.98\linewidth]{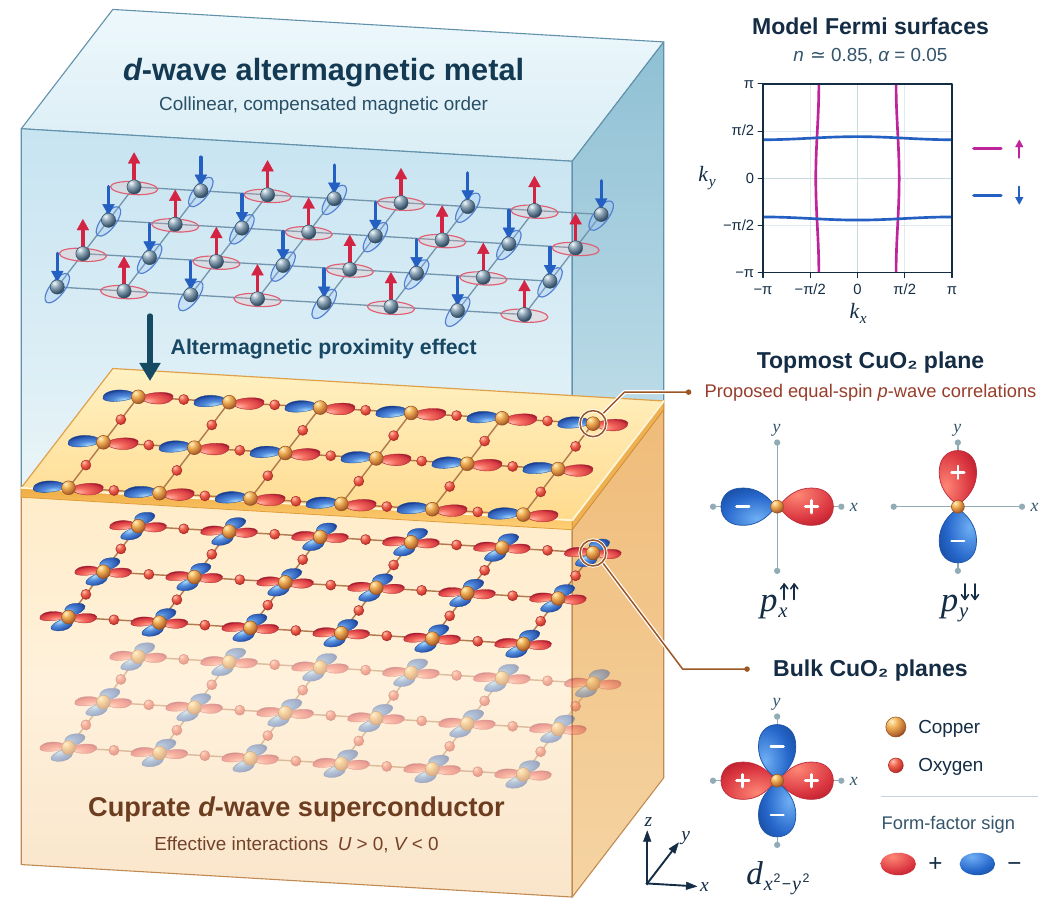}
    \caption{%
    \textbf{Proposed altermagnet--cuprate heterostructure for
    controlling interfacial pairing correlations.}
    A \(d\)-wave altermagnetic metal is placed in contact with
    a cuprate \(d\)-wave superconductor. Red and blue arrows
    indicate the compensated collinear magnetic configuration
    of the altermagnetic layer. Through the altermagnetic
    proximity effect, interfacial hybridization could imprint
    a momentum-dependent spin splitting of \(d_{x^2-y^2}\)
    symmetry on the electronic states of the adjacent
    \(\mathrm{CuO_2}\) layer.
    In the presence of onsite repulsion \(U>0\) and sufficient
    effective nearest-neighbour attraction \(V<0\), the resulting
    spin-dependent band geometry could favour directional
    equal-spin \(p\)-wave correlations near the interface.
    The uppermost \(\mathrm{CuO_2}\) plane illustrates the
\(p_x^{\uparrow\uparrow}\) bond structure as a representative
equal-spin component. The enlarged views on the right show
the symmetry-related \(p_x^{\uparrow\uparrow}\) and
\(p_y^{\downarrow\downarrow}\) pairing form factors, which
are connected by a \(90^\circ\) spatial rotation combined
with spin exchange. The corresponding
\(d_{x^2-y^2}\)-wave form factor is shown below for comparison.
Red and blue lobes denote positive and negative signs of
the pairing form factors, respectively.
    The deeper \(\mathrm{CuO_2}\) planes illustrate the
    intrinsic \(d_{x^2-y^2}\)-wave pairing symmetry of the
    cuprate. The inset shows the noninteracting spin-resolved Fermi
    surfaces of the effective model at \(n\simeq0.85\) and
    \(\alpha=0.05\), illustrating the orthogonal distortions
    associated with strong hopping anisotropy.
    The schematic represents a proposed experimental geometry.
    }
    \label{fig:supp_cuprate_proximity}
\end{figure}

\end{appendices}

\end{document}